\documentclass[amsmath,showpacs,nofootinbib,11pt,superscriptaddress]{revtex4-2}
\usepackage{graphicx}
\usepackage{dcolumn}
\usepackage{bm}
\usepackage{subcaption}
\usepackage{color} 
\usepackage{slashed}
\usepackage{float}
\usepackage{amsfonts}
\usepackage{multirow}
\DeclareUnicodeCharacter{202F}{\nobreak\thinspace}
\DeclareUnicodeCharacter{2212}{\ensuremath{-}}
\begin{document}
\newcommand{\overlr}{\stackrel{\leftrightarrow}{\partial}}
\newcommand{\hs}{\hspace*{0.5cm}}
\newcommand{\vs}{\vspace*{0.5cm}}
\newcommand{\be}{\begin{equation}}
\newcommand{\ee}{\end{equation}}
\newcommand{\bea}{\begin{eqnarray}}
\newcommand{\eea}{\end{eqnarray}}
\newcommand{\beal}{\begin{align}}
\newcommand{\eeal}{\end{align}}
\newcommand{\ben}{\begin{enumerate}}
\newcommand{\een}{\end{enumerate}}
\newcommand{\bde}{\begin{widetext}}
\newcommand{\ede}{\end{widetext}}
\newcommand{\nn}{\nonumber}
\newcommand{\crn}{\nonumber \\}
\newcommand{\Tr}{\mathrm{Tr}}
\newcommand{\non}{\nonumber}
\newcommand{\noi}{\noindent}
\newcommand{\al}{\alpha}
\newcommand{\la}{\lambda}
\newcommand{\bet}{\beta}
\newcommand{\ga}{\gamma}
\newcommand{\va}{\varphi}
\newcommand{\om}{\omega}
\newcommand{\pa}{\partial}
\newcommand{\+}{\dagger}
\newcommand{\fr}{\frac}
\newcommand{\bc}{\begin{center}}
\newcommand{\ec}{\end{center}}
\newcommand{\Ga}{\Gamma}
\newcommand{\de}{\delta}
\newcommand{\De}{\Delta}
\newcommand{\ep}{\epsilon}
\newcommand{\varep}{\varepsilon}
\newcommand{\ka}{\kappa}
\newcommand{\La}{\Lambda}
\newcommand{\si}{\sigma}
\newcommand{\Si}{\Sigma}
\newcommand{\ta}{\tau}
\newcommand{\up}{\upsilon}
\newcommand{\Up}{\Upsilon}
\newcommand{\ze}{\zeta}
\newcommand{\ps}{\psi}
\newcommand{\Ps}{\Psi}
\newcommand{\ph}{\phi}
\newcommand{\vph}{\varphi}
\newcommand{\Ph}{\Phi}
\newcommand{\Om}{\Omega}
\newcommand{\AdrHEPC}{Phenikaa Institute for Advanced Study, Phenikaa University, Nguyen Trac, Duong Noi, Hanoi 100000, Vietnam}
\newcommand{\AdrH}{Institute of Physics, Vietnam Academy of Science and Technology, 10 Dao Tan, Giang Vo, Hanoi 100000, Vietnam}

\title{A three-Higgs-doublet model for the 95 GeV excesses}

\author{Duong Van Loi}
\email{loi.duongvan@phenikaa-uni.edu.vn (corresponding author)}
\affiliation{\AdrHEPC} 
\author{N. T. Duy}
\email{ntduy@iop.vast.vn}
\affiliation{\AdrH}
\author{D. T. Binh}
\email{dinhthanhbinh@tdtu.edu.vn}
\affiliation{Laboratory of Advanced Materials and Natural Resources, Institute for
Advanced Study in Technology, Ton Duc Thang University, Ho Chi Minh City, Vietnam}
\affiliation{Faculty of Applied Sciences, Ton Duc Thang University, Ho Chi Minh City, Vietnam}
\author{Cao H. Nam}
\email{caohoangnam@duytan.edu.vn}
\affiliation{Institute of Theoretical and Applied Research, Duy Tan University, Hanoi 100000, Vietnam}
\affiliation{School of Engineering and Technology, Duy Tan University, Da Nang 550000, Vietnam}
\author{Van Que Tran}
\email{vqtran@phys.ncts.ntu.edu.tw}
\affiliation{Physics Division, National Center for Theoretical Sciences, National Taiwan University, Taipei 106319, Taiwan}
\affiliation{\AdrHEPC}

\date{\today}

\begin{abstract}
We investigate the 95 GeV excesses within an anomaly-free, family-dependent $U(1)_R$ extension of the Standard Model featuring three active Higgs doublets with distinct Yukawa structures. A radiatively induced vacuum expectation value and higher-dimensional Yukawa interactions alleviate the hierarchy required among the fundamental Yukawa couplings of charged fermions. Light neutrino masses arise through the interplay of the type-I seesaw and scotogenic mechanisms, while a residual gauge parity stabilizes a potential dark matter component. We identify a predominantly singlet-like scalar near 95 GeV with best-fit signal strengths $(\mu_{\gamma\gamma},\mu_{b\bar b},\mu_{\tau\tau})\simeq(0.206,0.087,0.489)$, accommodating the diphoton and $b\bar b$ excesses within their individual $1\sigma$ intervals and the ditau excess within $2\sigma$. The selected configurations satisfy the adopted Higgs, flavor, electroweak precision, and $Z'$ search constraints, including the top-associated Higgs production bound. Additional active scalars with masses around 700--800 GeV remain compatible with the adopted LHC reference limits. The scalar sector also passes the selected perturbative unitarity and one-loop vacuum tests, although global vacuum stability remains to be established.
\end{abstract}

\maketitle

\section{Introduction}
The discovery of the 125 GeV Higgs boson by the ATLAS and CMS collaborations confirmed the Higgs mechanism of electroweak symmetry breaking~\cite{ATLAS:2012yve,CMS:2012qbp}. Nevertheless, the origin of the charged-fermion mass hierarchy~\cite{ParticleDataGroup:2026aaa}, neutrino masses~\cite{Kajita:2016cak,McDonald:2016ixn}, and dark matter~\cite{Planck:2018vyg} remains unexplained within the Standard Model (SM). Extended Higgs sectors provide a promising avenue for addressing these issues, particularly in light of the excesses reported in searches for additional light scalars.

Considerable interest in light Higgs bosons has been driven by the diphoton excesses reported near 95 GeV. Following earlier indications from CMS~\cite{CMS-PAS-HIG-14-037,CMS:2018cyk}, the full Run 2 analysis found an excess at 95.4 GeV with a local (global) significance of $2.9\sigma$ ($1.3\sigma$)~\cite{CMS:2024yhz}. The corresponding ATLAS search reported a local significance of $1.7\sigma$~\cite{ATLAS:2024bjr}. An approximate combination of the reported signal strengths, $\mu_{\gamma\gamma}^{\mathrm{CMS}}=0.33^{+0.19}_{-0.12}$ and $\mu_{\gamma\gamma}^{\mathrm{ATLAS}}=0.18\pm0.10$, yields $\mu_{\gamma\gamma}^{\mathrm{comb}}=0.24^{+0.09}_{-0.08}$ with a local significance of approximately $3.1\sigma$~\cite{Biekotter:2023oen}. This is not an official experimental combination.

The diphoton excess is particularly intriguing in light of an earlier excess observed at LEP in the Higgs-strahlung process $e^+e^-\to Z\phi$, followed by $\phi\to b\bar b$. The LEP excess, centered around 98 GeV, has a local significance of approximately $2.3\sigma$ and a mass resolution compatible with a scalar near 95 GeV. The corresponding signal strength is $\mu_{b\bar b}^{\mathrm{LEP}}=0.117\pm0.057$~\cite{LEPWorkingGroupforHiggsbosonsearches:2003ing}. In addition, the CMS Collaboration reported an excess in searches for a low-mass resonance decaying into $\tau^+\tau^-$ pairs, with a preferred mass around 95--100 GeV and a signal strength of $\mu_{\tau\tau}^{\mathrm{CMS}}=1.2\pm0.5$~\cite{CMS-PAS-HIG-21-001,CMS:2022goy,Biekotter:2023oen}. Although none of these excesses is individually conclusive, their occurrence in a similar mass region motivates a common interpretation in terms of an additional Higgs boson.

A common interpretation of the 95 GeV excesses requires a light scalar with suitable gauge and Yukawa couplings while preserving the measured properties of the 125 GeV Higgs boson. Various SM extensions have been explored in this context, including two-Higgs-doublet models (2HDMs) with different Yukawa structures, additional scalar singlets or an inert doublet~\cite{Cacciapaglia:2016tlr,Biekotter:2021ovi,Benbrik:2022azi,Benbrik:2022tlg,Azevedo:2023zkg,Biekotter:2019kde,Heinemeyer:2021msz,Biekotter:2022jyr,Biekotter:2023jld,Biekotter:2023oen,Aguilar-Saavedra:2023tql,Dutta:2023cig,Belyaev:2023xnv,Benbrik:2022dja,Benbrik:2024ptw,Maniatis:2023aww,Benbrik:2025wkz,Hmissou:2025uep}, the next-to-minimal supersymmetric SM~\cite{Cao:2016uwt,Domingo:2018uim,Choi:2019yrv,Cao:2019ofo,Biekotter:2021qbc,Li:2022etb,Cao:2023gkc,Ellwanger:2023zjc,Ellwanger:2024vvs,Lian:2024smg,Ellwanger:2024txc,Cao:2024axg}, the Georgi--Machacek model and its extensions~\cite{Ahriche:2023wkj,Chen:2023bqr,Du:2025eop,Chen:2025vtg}, left--right symmetric models~\cite{Dev:2023kzu,Bonilla:2023wok,Wang:2026rde}, and models with additional Abelian gauge symmetries~\cite{Liu:2018xsw,Aguilar-Saavedra:2020wrj,Borah:2023hqw,Gao:2024ljl,Ge:2024rdr,Sun:2026zdp}. Scalar mixing, distinct Yukawa structures, and additional loop contributions play important roles in accommodating these excesses.

The charged-fermion mass hierarchy also motivates extensions of the SM. Hierarchical VEVs in models with family-dependent Yukawa couplings can reduce the need for strongly hierarchical fundamental Yukawa couplings~\cite{Davidson:2005cw,Maniatis:2007vn,Nishi:2007dv,Ivanov:2007de,Ivanov:2011ae,VanDong:2022cin,Ivanov:2012fp,Keus:2013hya,GonzalezFelipe:2013xok,FernandezNavarro:2023rhv,FernandezNavarro:2024hnv,Davighi:2023evx,Chang:1986bp,Kanemura:2012rj,Kanemura:2013qva,Nomura:2017ezy,VanLoi:2026vqn}. Neutrino masses may arise through seesaw or radiative mechanisms~\cite{Minkowski:1977sc,Gell-Mann:1979vob,Yanagida:1979as,Glashow:1979nm,Mohapatra:1979ia,Mohapatra:1980yp,Lazarides:1980nt,Schechter:1980gr,Schechter:1981cv,Zee:1980ai,Zee:1985id,Babu:1988ki}; the scotogenic mechanism links the latter to dark matter stability~\cite{Ma:2006km,Krauss:2002px}. Related connections with the 95 GeV signals have been explored in Refs.~\cite{Biekotter:2021ovi,Dutta:2023cig,Hmissou:2025uep}.

Extensions of the SM based on an additional $U(1)_R$ gauge symmetry acting exclusively on right-handed fermions have been investigated, particularly in the context of neutrino masses and neutral gauge boson phenomenology~\cite{Nomura:2017ezy,Nam:2019zaa,VanLoi:2026vqn}. We consider an anomaly-free, family-dependent realization with three active Higgs doublets. A tree-level induced VEV $v_2$, a radiatively induced VEV $v_1$, and higher-dimensional Yukawa operators link the hierarchy of fermion masses to nonuniversal Higgs couplings.

We investigate whether a predominantly singlet-like scalar near 95 GeV can accommodate the reported excesses while preserving the measured properties of the 125 GeV Higgs boson. Particular attention is paid to the top-associated production bound and the enhanced first-generation couplings of predominantly $\phi_1$-like scalars. We also examine neutrino mass generation, the residual parity, flavor and collider constraints, electroweak precision observables, and the radiative sensitivity of the scalar sector.

The remainder of this paper is organized as follows. In Sec.~\ref{model}, we introduce the gauge symmetry and particle content, explain the origins of the Higgs VEVs, and discuss the scalar spectrum. Section~\ref{fermionmass} addresses charged-fermion masses and mixing, as well as neutrino mass generation. In Sec.~\ref{95GeV}, we investigate the 95 GeV excesses and present our numerical analysis. Flavor constraints and collider phenomenology are discussed in Secs.~\ref{sec:flavor} and~\ref{sec:collider}, respectively. Our conclusions are presented in Sec.~\ref{conclu}. The appendices provide further details of the scalar potential, boundedness-from-below conditions, vacuum structure, and inert scalar mass matrices.

\section{\label{model}The model}
\subsection{Gauge symmetry and particle content}
We consider $G_{\rm SM}\otimes U(1)_R$, where $G_{\rm SM}=SU(3)_C\otimes SU(2)_L\otimes U(1)_Y$. The $U(1)_R$ charges of fermions are family dependent and assigned exclusively to right-handed states.

The fermion content and the corresponding charge assignments are summarized in Table~\ref{tab1}. To obtain an anomaly-free realization of $U(1)_R$, we impose the vanishing of the linear and cubic charge sums separately for each fermion species $f=u,d,e,\nu$. Denoting the $U(1)_R$ charge of the right-handed fermion in generation $a$ by $r_{f_a}$, we require
\be
r_{f_1}+r_{f_2}+r_{f_3}=0,\hs r_{f_1}^3+r_{f_2}^3+r_{f_3}^3=0.
\label{eq:anomaly_conditions}
\ee
Using the identity $a^3+b^3+c^3-3abc=(a+b+c)(a^2+b^2+c^2-ab-bc-ca)$, these relations imply $r_{f_1}r_{f_2}r_{f_3}=0$. Thus, at least one generation of each fermion species is neutral under $U(1)_R$. We choose $r_{f_3}=0$, yielding $r_{f_1}=-r_{f_2}\equiv r_f$. The $[U(1)_Y]^2U(1)_R$ anomaly then vanishes, while cancellation of the $U(1)_Y[U(1)_R]^2$ anomaly requires $2r_u^2=r_d^2+r_e^2$. We adopt the solution $r_d=r_e=-r_u$ and normalize the charges by setting $r_u=6r$, where $r$ is an arbitrary nonzero parameter. The right-handed neutrinos are assigned charges $(r,-r,0)$, which preserve anomaly cancellation and permit the Yukawa interactions needed for neutrino-mass generation. With these assignments, all gauge and mixed gravitational anomalies vanish, while the right-handed neutrinos are introduced to generate neutrino masses rather than to restore anomaly cancellation.

\begin{table}[h!]
\bc
\begin{tabular}{lccccccccccccc}
\hline\hline
Field & $q_{aL}=(u_{aL}, d_{aL})^T$ & $d_{1R}$ & $d_{2R}$ & $d_{3R}$ & $u_{1R}$ & $u_{2R}$ & $u_{3R}$\\ \hline
$G_\mathrm{SM}$ & $({\bf 3},{\bf 2},\fr 1 6)$ & $({\bf 3},{\bf 1},-\fr 1 3)$ & $({\bf 3},{\bf 1},-\fr 1 3)$ & $({\bf 3},{\bf 1},-\fr 1 3)$ & $({\bf 3},{\bf 1},\fr 2 3)$ & $({\bf 3},{\bf 1},\fr 2 3)$ & $({\bf 3},{\bf 1},\fr 2 3)$\\
$U(1)_R$ & $0$ & $-6r$ & $6r$ & $0$ & $6r$ & $-6r$ & $0$\\
$P_R$ & $+$ & $+$ & $+$ & $+$ & $+$ & $+$ & $+$ \\\hline
Field & $l_{aL}=(\nu_{aL},e_{aL})^T$ & $e_{1R}$ & $e_{2R}$ & $e_{3R}$ & $\nu_{1R}$ & $\nu_{2R}$ & $\nu_{3R}$\\ \hline
$G_\mathrm{SM}$ & $({\bf 1},{\bf 2},-\fr 1 2)$ & $({\bf 1},{\bf 1},-1)$ & $({\bf 1},{\bf 1},-1)$ & $({\bf 1},{\bf 1},-1)$ & $({\bf 1},{\bf 1},0)$ & $({\bf 1},{\bf 1},0)$ & $({\bf 1},{\bf 1},0)$\\
$U(1)_R$ & $0$ & $-6r$ & $6r$ & $0$ & $r$ & $-r$ & $0$\\
$P_R$ & $+$ & $+$ & $+$ & $+$ & $-$ & $-$ & $+$\\
\hline\hline
\end{tabular}
\caption[]{\label{tab1}Fermion content and charge assignments under $G_{\rm SM}\otimes U(1)_R$. The residual parity is given by $P_R=(-1)^{R/r}$.}
\ec
\end{table}

The scalar sector comprises three Higgs doublets $\phi_{1,2,3}$, a complex singlet $\chi$, an inert doublet $\eta$, and two inert singlets $\rho_{1,2}$, with quantum numbers listed in Table~\ref{tab2}. The singlet $\chi$ is responsible for spontaneous $U(1)_R$ symmetry breaking, while $\phi_3$ carries the largest electroweak VEV and provides renormalizable Yukawa interactions for the third-generation charged fermions. The additional scalars facilitate the radiative generation of the VEV of $\phi_1$ and the scotogenic mechanism for neutrino masses. When $\chi$ acquires a nonzero VEV, $U(1)_R$ is spontaneously broken to a residual discrete symmetry, $P_R=(-1)^{R/r}$. As shown in Table~\ref{tab2}, the scalar fields acquiring VEVs are even under $P_R$, whereas the inert fields $\eta$ and $\rho_{1,2}$ are odd. Consequently, the residual parity remains unbroken in the desired vacuum configuration, stabilizing the lightest $P_R$-odd particle and constraining the interactions responsible for radiative mass generation.

\begin{table}[h!]
\bc
\begin{tabular}{lccccccccccccc}
\hline\hline
Field & $\phi_1=\begin{pmatrix} \phi^+_1\\ \phi^0_1 \end{pmatrix}$ & $\phi_2=\begin{pmatrix} \phi^+_2\\ \phi^0_2 \end{pmatrix}$ & $\phi_3=\begin{pmatrix} \phi^+_3\\ \phi^0_3 \end{pmatrix}$ & $\chi$ & $\eta=\begin{pmatrix} \eta^+\\ \eta^0 \end{pmatrix}$ & $\rho_1$ & $\rho_2$\\ \hline
$G_\mathrm{SM}$ & $({\bf 1},{\bf 2},\fr 1 2)$ & $({\bf 1},{\bf 2},\fr 1 2)$ & $({\bf 1},{\bf 2},\fr 1 2)$ & $({\bf 1},{\bf 1},0)$ & $({\bf 1},{\bf 2},\fr 1 2)$ & $({\bf 1},{\bf 1},0)$ & $({\bf 1},{\bf 1},0)$\\
$U(1)_R$ & $6r$ & $-2r$ & $0$ & $2r$ & $r$ & $r$ & $3r$\\
$P_R$ & $+$ & $+$ & $+$ & $+$ & $-$ & $-$ & $-$\\
VEV & $\fr{v_1}{\sqrt2}$ & $\fr{v_2}{\sqrt2}$ & $\fr{v_3}{\sqrt2}$ & $\frac{\La}{\sqrt2}$& $0$ & $0$ & $0$\\
\hline\hline
\end{tabular}
\caption[]{\label{tab2}Scalar content and charge assignments under $G_{\rm SM}\otimes U(1)_R$. The last row shows the VEVs, where only $\phi_{1,2,3}$ and $\chi$ acquire VEVs, while the $P_R$-odd scalars remain inert.}
\ec
\end{table}

We consider
\be
v_1\ll v_2,v_3\ll\La,\label{vevs}
\ee
with the electroweak scale $v^2=v_1^2+v_2^2+v_3^2\simeq(246~\mathrm{GeV})^2$. The doublet $\phi_2$ contributes to electroweak symmetry breaking but couples to charged fermions only through higher-dimensional operators.

\subsection{Tree-level and radiatively induced Higgs VEVs}
\begin{figure}[h]
\centering
\includegraphics[scale=0.7]{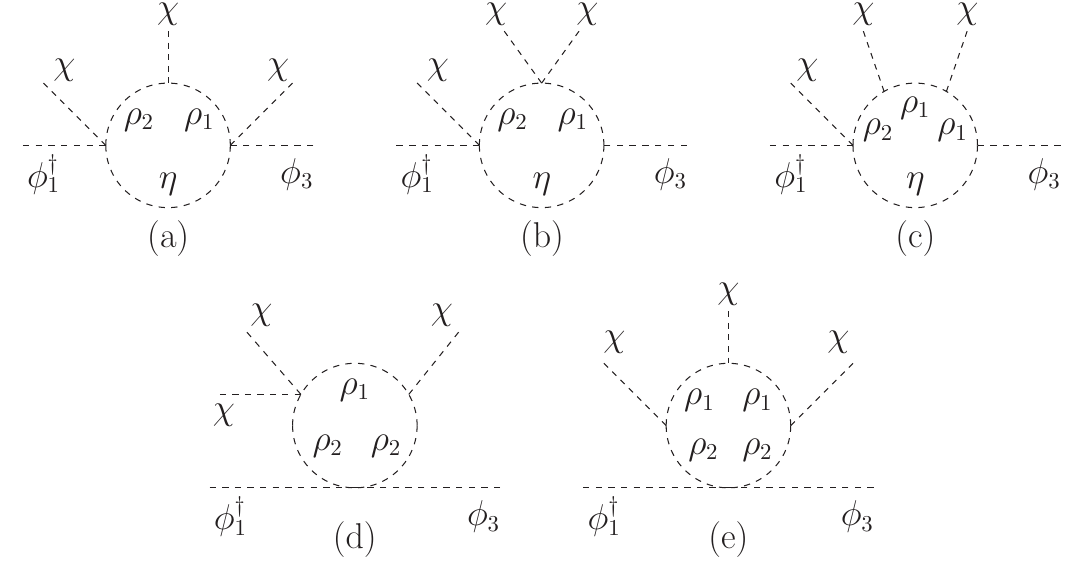}
\caption{\label{Plotvev} Representative one-loop diagrams generating the effective bilinear interaction $\mu_{31}^2\phi_3^\dagger\phi_1$ after spontaneous $U(1)_R$ symmetry breaking.}\label{diagvev}
\end{figure}

Appendices~\ref{poten}, \ref{condition1}, and \ref{condition2} give the scalar potential, boundedness-from-below (BFB) conditions, and vacuum analysis. When $\chi$ acquires a VEV, $\tilde\mu_1(\phi_3^\dagger\phi_2)\chi+\mathrm{H.c.}$ generates the bilinear $\tilde\mu_1\La(\phi_3^\dagger\phi_2+\mathrm{H.c.})/\sqrt2$, inducing $v_2$ after $\phi_3$ acquires a VEV. The analogous bilinear $\phi_3^\dagger\phi_1$ is forbidden before symmetry breaking but arises from the inert interactions involving $\tilde\mu_{2,4,5}$ and $\la_{36,39,42,43}$ through the one-loop diagrams in Fig.~\ref{diagvev}.

The radiative contribution to the effective scalar potential can be parametrized by the gauge-invariant dimension-five operator \be
V_{\rm eff}\supset C_5(\phi_3^\dagger\phi_1)(\chi^*)^3+\mathrm{H.c.},
\label{eq:Veff}
\ee
where $C_5$ has mass dimension $-1$ and is assumed to be real. After spontaneous $U(1)_R$ symmetry breaking, this operator generates the effective bilinear parameter $\mu_{31}^2=C_5\La^3/(2\sqrt2)$. Although the operator is allowed by the gauge symmetry, we assume that its independent UV contribution is negligible compared with the radiative contribution from the inert scalar sector. This assumption requires an additional suppression mechanism in a UV completion. We retain the full field dependence of the dimension-five operator in the matched potential to preserve the gauge Goldstone directions. Since the relevant mass insertions need not be small compared with the diagonal mass-squared parameters, we determine $\mu_{31}^2$ directly from the one-loop Coleman--Weinberg potential of the inert scalar sector,
\be
V_{\rm CW}^{\rm inert}(\mathbf b)=\frac{1}{64\pi^2}
\left\{
\sum_{j=1}^3\sum_{X=R,I}m_{X_j}^4(\mathbf b)
\left[\ln\frac{m_{X_j}^2(\mathbf b)}{Q^2}-\frac32\right]
+2m_{\eta^\pm}^4(\mathbf b)
\left[\ln\frac{m_{\eta^\pm}^2(\mathbf b)}{Q^2}-\frac32\right]
\right\},
\ee
where $\mathbf b=(b_1,b_2,b_3,b_\chi)$ denotes the real neutral scalar backgrounds, defined by $\phi_a^0=b_a/\sqrt2$ and $\chi=b_\chi/\sqrt2$, and $Q$ is the renormalization scale. The field-dependent masses are obtained by diagonalizing the complete inert scalar mass matrices given in Appendix~\ref{app:scalarmass}. Matching the loop-induced tadpole to the effective bilinear interaction yields
\be
\mu_{31}^2=
\frac{1}{v_3}
\left.
\frac{\partial V_{\rm CW}^{\rm inert}}{\partial b_1}
\right|_{\mathbf b=(0,v_2,v_3,\La)}.
\label{mu31}
\ee
The exact stationary equations are given in Appendix~\ref{condition2}. This matching prescription determines the leading radiatively induced tadpole without expanding in the inert scalar mass insertions. At fixed scalar-potential parameters, the explicit renormalization-scale dependence cancels between the CP-even and CP-odd contributions, yielding $\mu_{31}^2\simeq-2321.60$ GeV$^2$ for the benchmark presented below. The resulting dimension-five operator provides a gauge-invariant effective description of this contribution, rather than a complete matching of the field-dependent one-loop potential. Defining $m_{1,\rm eff}^2=\mu_1^2+[(\la_5+\la_8)v_3^2+(\la_{10}+\la_{12})v_2^2+\la_{13}\La^2]/2$, one obtains, for small $v_1$,
\be
v_1\simeq-\frac{\mu_{31}^2 v_3}{m_{1,\rm eff}^2},\hs v_2\simeq-\frac{\sqrt2\tilde\mu_1v_3\La}{2\mu_2^2+2\la_2v_2^2+(\la_6+\la_9)v_3^2+\la_{11}\La^2}.
\ee
For $m_{1,\rm eff}^2>0$, $v_1$ is suppressed by the loop-induced parameter $\mu_{31}^2$, whereas $v_2$ can be comparable to $v_3$.

\subsection{Scalar spectrum}
\subsubsection{$P_R$-even scalar spectrum}
The $P_R$-even scalar fields are parametrized as
\bea
\phi_a=\begin{pmatrix}\phi_a^+\\\dfrac{v_a+S_a+iA_a}{\sqrt{2}}\end{pmatrix},
\hs\chi=\frac{\La+S_\chi+iA_\chi}{\sqrt{2}},
\eea
where $a=1,2,3$. We assume a CP-conserving vacuum with real and positive VEVs, satisfying Eq.~(\ref{vevs}). Since only these fields acquire nonzero VEVs, spontaneous symmetry breaking proceeds as $SU(2)_L\otimes U(1)_Y\otimes U(1)_R\to U(1)_Q\otimes P_R$. Of the fourteen real scalar degrees of freedom, four are absorbed by the massive gauge bosons. The corresponding Goldstone modes are $G_W^\pm$, $G_Z$, and $G_{Z'}$. The remaining ten degrees of freedom correspond to two charged Higgs pairs, two CP-odd neutral scalars, and four CP-even neutral scalars.

In the charged sector, the mass-squared matrix in the basis $\Phi^\pm=(\phi_1^\pm,\phi_2^\pm,\phi_3^\pm)^T$ is given by
\bea
M^2_C=\begin{pmatrix}
-\frac{\la_8v_3^2+\la_{12}v_2^2}{2}-\fr{\mu_{31}^2v_3}{v_1} & \frac12\la_{12}v_1v_2 & \mu_{31}^2+\frac12\la_8v_1v_3 \\
 & -\frac{\la_9v_3^2+\la_{12}v_1^2}{2}-\fr{\tilde{\mu}_1v_3\La}{\sqrt2 v_2} & \frac12(\sqrt2\tilde{\mu}_1\La+\la_9v_2v_3) \\
 &  & -\frac{\la_8v_1^2+\la_9v_2^2}{2}-\fr{\mu_{31}^2v_1}{v_3}-\fr{\tilde{\mu}_1v_2\La}{\sqrt2 v_3}
\end{pmatrix}.
\label{charged-matrix}
\eea
Here and in the following, only the independent entries of symmetric mass-squared matrices are displayed, with the lower triangular entries fixed by symmetry. The charged Goldstone boson is identified exactly as $G_W^\pm=(v_1\phi_1^\pm+v_2\phi_2^\pm+v_3\phi_3^\pm)/v$. An orthonormal basis of the subspace perpendicular to the Goldstone mode can be chosen as
\be
H_A^\pm=\frac{v_2}{v_{12}}\phi_1^\pm-\frac{v_1}{v_{12}}\phi_2^\pm,\hs
H_B^\pm=\frac{v_3v_1}{vv_{12}}\phi_1^\pm+\frac{v_3v_2}{vv_{12}}\phi_2^\pm-\frac{v_{12}}v\phi_3^\pm,
\ee
with $v_{12}^2=v_1^2+v_2^2$. Defining $U_C$ by $\Phi^\pm=U_C(H_A^\pm,H_B^\pm,G_W^\pm)^T$, we rotate the physical block of $\tilde M_C^2=U_C^TM_C^2U_C$:
\be
H_1^\pm=c_{\varphi_1}H_A^\pm-s_{\varphi_1}H_B^\pm,\hs H_2^\pm=s_{\varphi_1}H_A^\pm+c_{\varphi_1}H_B^\pm.
\ee
Here $\tan2\varphi_1=2(\tilde M_C^2)_{12}/[(\tilde M_C^2)_{22}-(\tilde M_C^2)_{11}]$; the eigenvalues are
\be
m_{H_{1,2}^\pm}^2=\frac12\left[(\tilde M_C^2)_{11}+(\tilde M_C^2)_{22}\mp\sqrt{[(\tilde M_C^2)_{11}-(\tilde M_C^2)_{22}]^2+4(\tilde M_C^2)_{12}^2}\right].
\ee
The mixing angle is chosen consistently with the mass ordering. For $v_1\ll v_2,v_3$, $H_A^\pm\simeq\phi_1^\pm$ and $H_B^\pm\simeq(v_3\phi_2^\pm-v_2\phi_3^\pm)/v$. Their mixing is suppressed for nondegenerate diagonal entries and small off-diagonal terms. Depending on the mass ordering, either $H_1^\pm$ or $H_2^\pm$ can be predominantly $\phi_1^\pm$.

In the CP-odd sector, retaining the full field dependence of the dimension-five operator in Eq.~(\ref{eq:Veff}) and imposing the stationary conditions, the mass-squared matrix in the basis $(A_1,A_2,A_3,A_\chi)^T$ is given by
\be
M_A^2=\begin{pmatrix}
-\fr{\mu_{31}^2v_3}{v_1} &
0 &
\mu_{31}^2 &
\fr{3\mu_{31}^2v_3}{\La}\\
&
-\fr{\tilde{\mu}_1v_3\La}{\sqrt2v_2} &
\fr{\tilde{\mu}_1\La}{\sqrt2} &
-\fr{\tilde{\mu}_1v_3}{\sqrt2}\\
&
&
-\fr{\mu_{31}^2v_1}{v_3}-\fr{\tilde{\mu}_1v_2\La}{\sqrt2v_3} &
\fr{\tilde{\mu}_1v_2}{\sqrt2}-\fr{3\mu_{31}^2v_1}{\La}\\
&
&
&
-\fr{\tilde{\mu}_1v_2v_3}{\sqrt2\La}
-\fr{9\mu_{31}^2v_1v_3}{\La^2}
\end{pmatrix}.
\label{cpodd-matrix}
\ee
The two neutral gauge Goldstone directions are proportional to $\mathbf g_Z=(v_1,v_2,v_3,0)^T$ and $\mathbf g_R=(3v_1,-v_2,0,\La)^T$. The mass-squared matrix satisfies $M_A^2\mathbf g_Z=0$ and $M_A^2\mathbf g_R=0$, as required by the spontaneously broken gauge symmetries. The physical neutral Goldstone modes associated with $Z$ and $Z'$ are linear combinations of these two directions. The CP-odd mass eigenstates are defined by $(A_1,A_2,A_3,A_\chi)^T=U_A(G_1,G_2,\mathcal A_1,\mathcal A_2)^T$, where the orthogonal matrix $U_A$ satisfies $U_A^TM_A^2U_A={\rm diag}(0,0,m_{\mathcal A_1}^2,m_{\mathcal A_2}^2)$. Here, $G_1$ and $G_2$ span the neutral Goldstone subspace. The two physical CP-odd scalars are ordered according to their masses, $m_{\mathcal A_1}\leq m_{\mathcal A_2}$. We determine their masses and mixing matrix by numerically diagonalizing the complete mass-squared matrix.

We now consider the CP-even neutral sector. After imposing the stationary conditions of the effective scalar potential, the mass-squared matrix in the basis $S=(S_1,S_2,S_3,S_\chi)^T$ takes the form
\be
M_S^2=\begin{pmatrix}
2\la_1v_1^2-\fr{\mu_{31}^2v_3}{v_1} &(\la_{10}+\la_{12})v_1v_2 &(\la_5+\la_8)v_1v_3+\mu_{31}^2 &
\la_{13}v_1\La+\fr{3\mu_{31}^2v_3}{\La}\\
&2\la_2v_2^2-\fr{\tilde{\mu}_1v_3\La}{\sqrt2v_2} &(\la_6+\la_9)v_2v_3+\fr{\tilde{\mu}_1\La}{\sqrt2} &\la_{11}v_2\La+\fr{\tilde{\mu}_1v_3}{\sqrt2}\\
&&2\la_3v_3^2-\fr{\mu_{31}^2v_1}{v_3}-\fr{\tilde{\mu}_1v_2\La}{\sqrt2v_3} &\la_7v_3\La+\fr{\tilde{\mu}_1v_2}{\sqrt2}+\fr{3\mu_{31}^2v_1}{\La}\\
&&&2\la_4\La^2-\fr{\tilde{\mu}_1v_2v_3}{\sqrt2\La}+\fr{3\mu_{31}^2v_1v_3}{\La^2}\end{pmatrix}.
\label{MSevenentries}
\ee
For sufficiently small $\la_4$, the diagonal $S_\chi$ mass-squared entry can remain near the electroweak scale despite $\La\gg v$. The small $v_1$ suppresses mixing of $S_1$ when $\mu_{31}^2\propto v_1$, whereas the mixing among $S_2,S_3,S_\chi$ need not be small, permitting a light singlet-like scalar with a doublet component.

The four physical CP-even states are defined by $h_i=O_{1i}S_1+O_{2i}S_2+O_{3i}S_3+O_{\chi i}S_\chi$ for $i=1,\ldots,4$. Here, the orthogonal matrix $O$ diagonalizes the complete CP-even mass-squared matrix according to $O^TM_S^2O={\rm diag}(m_{h_1}^2,m_{h_2}^2,m_{h_3}^2,m_{h_4}^2)$. The physical states are ordered according to their masses, and their masses and mixing matrix are determined numerically. The CP-even direction aligned with the electroweak vacuum is $H_{\rm SM}=(v_1S_1+v_2S_2+v_3S_3)/v$. Neglecting the small neutral gauge-boson mixing, the coupling of a physical CP-even scalar to weak gauge boson pairs, normalized to the corresponding SM Higgs coupling, is $\kappa_V^i=(v_1O_{1i}+v_2O_{2i}+v_3O_{3i})/v$ for $V=W,Z$. Thus, $\kappa_V^i$ measures the projection of $h_i$ onto the electroweak vacuum direction. 

\subsubsection{$P_R$-odd scalar spectrum}
The $P_R$-odd scalar sector contains the inert doublet $\eta$ and two complex singlets $\rho_{1,2}$. The charged scalar has mass squared $m_{\eta^\pm}^2=\mu_5^2+(\la_{21}v_3^2+\la_{25}v_2^2+\la_{29}v_1^2+\la_{33}\La^2)/2$. We write $\eta^0=(R+iI)/\sqrt2$ and $\rho_a=(R_a+iI_a)/\sqrt2$ ($a=1,2$). The corresponding mass matrices $M_R^2,M_I^2$ are given in Appendix~\ref{app:scalarmass}.

In the bases $S_R=(R,R_1,R_2)^T$ and $S_I=(I,I_1,I_2)^T$, the matrices are diagonalized by
\be
O_R^TM_R^2O_R={\rm diag}(m_{\mathcal R_1}^2,m_{\mathcal R_2}^2,m_{\mathcal R_3}^2),\hs
O_I^TM_I^2O_I={\rm diag}(m_{\mathcal I_1}^2,m_{\mathcal I_2}^2,m_{\mathcal I_3}^2).
\ee
The physical masses are positive and arranged in ascending order within each CP sector. The mass eigenstates are defined through $S_R=O_R(\mathcal R_1,\mathcal R_2,\mathcal R_3)^T$ and $S_I=O_I(\mathcal I_1,\mathcal I_2,\mathcal I_3)^T$, with inert-doublet fractions $|(O_{R,I})_{1j}|^2$.

For an analytical description of the light neutral scalar sector, the mass matrices may be written in block form,
\be
M_{R,I}^2=\begin{pmatrix}
A_{R,I}&B_{R,I}\\
B_{R,I}^T&C_{R,I}
\end{pmatrix},
\ee
where $A_{R,I}$ are the doublet entries, $C_{R,I}$ the $2\times2$ singlet matrices, and $B_{R,I}$ the mixing blocks. For sufficiently heavy singlets and small mixing, $m_{\mathcal R_1,\mathcal I_1}^2\simeq A_{R,I}-B_{R,I}C_{R,I}^{-1}B_{R,I}^T$. Although $A_R=A_I$, the couplings $\tilde\mu_4,\la_{36,39,40,42,43}$ enter the two matrices with different signs, so mixing induces the splitting $m_{\mathcal R_1}^2-m_{\mathcal I_1}^2\simeq B_IC_I^{-1}B_I^T-B_RC_R^{-1}B_R^T$. Such a splitting, together with the difference in the inert-doublet fractions of the neutral scalar mass eigenstates, plays an essential role in radiative neutrino-mass generation. In particular, the one-loop scotogenic contribution depends on the difference between the CP-even and CP-odd scalar contributions and vanishes when their masses and inert-doublet fractions coincide pairwise.

If electrically neutral, the lightest $P_R$-odd particle can constitute a stable dark matter component. Related relic-abundance and direct-detection phenomenology has been studied in Refs.~\cite{VanLoi:2026vqn,VanLoi:2025fmy,VanDong:2024lry,VanLoi:2024ptt,VanDong:2023xbd}; a dedicated investigation here is left for future work.

\section{\label{fermionmass}Mass and mixing of fermions}
\subsection{Charged fermions}
The charged-fermion masses arise from both renormalizable and higher-dimensional Yukawa interactions. The first-generation masses are suppressed by the radiatively induced VEV $v_1$, whereas the second-generation masses arise from dimension-six operators. The third-generation masses receive contributions from both renormalizable and dimension-five operators. The relevant Yukawa Lagrangian is
\bea
\mathcal L_{\rm Yuk}&\supset&h^e_{a1}\bar l_{aL}\phi_1e_{1R}+h^d_{a1}\bar q_{aL}\phi_1d_{1R}
+h^u_{a1}\bar q_{aL}\tilde\phi_1u_{1R}\crn
&&+h^e_{a3}\bar l_{aL}\phi_3e_{3R}+h^d_{a3}\bar q_{aL}\phi_3d_{3R}+h^u_{a3}\bar q_{aL}\tilde\phi_3u_{3R}\crn
&&+\fr{h^{\prime e}_{a3}}{M}\bar l_{aL}\phi_2\chi e_{3R}+\fr{h^{\prime d}_{a3}}{M}\bar q_{aL}\phi_2\chi d_{3R}+\fr{h^{\prime u}_{a3}}{M}\bar q_{aL}\tilde\phi_2\chi^*u_{3R}\crn
&&+\fr{h^e_{a2}}{M^2}\bar l_{aL}\phi_2(\chi^*)^2e_{2R}+\fr{h^d_{a2}}{M^2}\bar q_{aL}\phi_2(\chi^*)^2d_{2R}+\fr{h^u_{a2}}{M^2}\bar q_{aL}\tilde\phi_2\chi^2u_{2R}
+\text{H.c.},
\eea
where $a=1,2,3$ and $M$ denotes the characteristic scale of the ultraviolet physics responsible for the effective Yukawa operators.

After spontaneous symmetry breaking, the charged-fermion mass matrices can be written as
\be
M_f=-\frac{1}{\sqrt2}(w_1h_1^f,w_2h_2^f,w_3\bar h_3^f),
\ee
where $f=u,d,e$, $h_i^f=(h_{1i}^f,h_{2i}^f,h_{3i}^f)^T$, and $\bar h_3^f=h_3^f+\epsilon(v_2/v_3)h_3^{\prime f}$ with $\epsilon=\La/(\sqrt2 M)$. We define the characteristic mass scales as $w_1=v_1$, $w_2=\epsilon^2v_2$, and $w_3=v_3$. For $v_1\ll\epsilon^2v_2\ll v_3$, one obtains $w_1\ll w_2\ll w_3$, even when $v_2$ and $v_3$ are comparable. We note that the gauge symmetry and the residual parity also permit the dimension-seven Yukawa interactions $\mathcal L\supset\frac{1}{M^3}[c^u_{a1}\bar q_{aL}\tilde\phi_3(\chi^*)^3u_{1R}
+c^d_{a1}\bar q_{aL}\phi_3\chi^3d_{1R}+c^e_{a1}\bar l_{aL}\phi_3\chi^3e_{1R}]+\mathrm{H.c.}$ After symmetry breaking, these operators generate additional contributions to the first column of the charged-fermion mass matrices, $(\delta M_f)_{a1}=-v_3\epsilon^3c^f_{a1}/\sqrt2$. Despite their higher operator dimension, these contributions need not be negligible compared with those proportional to the radiatively induced VEV $v_1$. The mechanism considered here therefore requires
$\|\mathbf c_7^f\|/\|\mathbf h_1^f\|\ll v_1/(v_3\epsilon^3)$, where $\mathbf c_7^f$ and $\mathbf h_1^f$ denote the corresponding dimension-seven and renormalizable Yukawa vectors, respectively. We assume that the independent dimension-seven coefficients are sufficiently suppressed by the UV dynamics. Establishing such a suppression mechanism requires a specific UV completion, which is beyond the scope of this work. For the benchmark presented below, requiring the dimension-seven contribution to be smaller than $10\%$ of the renormalizable contribution to the first mass column yields $\|\mathbf c_7^f\|\lesssim(2.20,4.78,0.868)\times10^{-4}$ for $f=u,d,e$, respectively.

Since $M_f$ is generally complex and non-Hermitian, it is diagonalized by a bi-unitary transformation, $V_L^{f\dagger}M_fV_R^f=\hat M_f=\mathrm{diag}(m_{f_1},m_{f_2},m_{f_3})$. The charged-fermion mass spectrum follows from $M_fM_f^\dagger=\frac12\left(w_1^2h_1^fh_1^{f\dagger}+w_2^2h_2^fh_2^{f\dagger}+w_3^2\bar h_3^f\bar h_3^{f\dagger}\right)$. In the hierarchical regime $w_1\|h_1^f\|\ll w_2\|h_2^f\|\ll w_3\|\bar h_3^f\|$, the leading-order fermion masses are
\be
m_{f_3}\simeq\frac{v_3}{\sqrt2}\|\bar h_3^f\|,\hs m_{f_2}\simeq\frac{\epsilon^2v_2}{\sqrt2}\|h_{2\perp}^f\|,\hs m_{f_1}\simeq\frac{v_1}{\sqrt2}\|h_{1\perp}^f\|,
\ee
where the orthonormal Yukawa directions are defined by
\bea
h_{2\perp}^f&=&(I-n_3^fn_3^{f\dagger})h_2^f,\hs h_{1\perp}^f=(I-n_3^fn_3^{f\dagger}-n_2^fn_2^{f\dagger})h_1^f,\\
n_3^f&=&\frac{\bar h_3^f}{\|\bar h_3^f\|},\hs n_2^f=\frac{h_{2\perp}^f}{\|h_{2\perp}^f\|},\hs n_1^f=\frac{h_{1\perp}^f}{\|h_{1\perp}^f\|}.
\eea
Comparable projected Yukawa norms would transmit the hierarchy of the characteristic scales $w_i$ to the fermion masses; more generally, the masses depend on both the VEV hierarchy and the Yukawa norms.

At leading order, $V_L^f\simeq(n_1^f,n_2^f,n_3^f)$ and $(V_{\rm CKM})_{ij}=(V_L^{u\dagger}V_L^d)_{ij}\simeq n_i^{u\dagger}n_j^d$. Quark mixing thus originates from the relative misalignment of the up- and down-quark Yukawa directions. All three charged fermions in each sector acquire nonzero masses if the effective Yukawa vectors are linearly independent and the corresponding mass scales are nonzero, as follows from the exact relation
\be
m_{f_1}m_{f_2}m_{f_3}=|\det M_f|
=\frac{v_1v_2v_3\La^2}{4\sqrt2 M^2}
\left|\det(h_1^f,h_2^f,\bar h_3^f)\right|.
\ee

To demonstrate that this framework can accommodate the measured fermion spectrum and quark mixing, we construct a representative benchmark using the charged-lepton masses, quark masses, and CKM observables~\cite{Xing:2020ijf,ParticleDataGroup:2026aaa}:
\bea
m_{e}&=&0.4883266(17)~\text{MeV},\hs m_{\mu }=102.87267(21)~\text{MeV},\hs m_{\tau }=1747.43(12)~\text{MeV},\\
m_{u}&=&1.24(22)~\text{MeV},\hs m_{d}=2.69(19)~\text{MeV},\hs m_{s}=53.5(4.6)~\text{MeV}, \\
m_{c}&=&0.62(2)~\text{GeV},\hs m_{b}=2.86(3)~\text{GeV},\hs m_{t}=172.9(4)~\text{GeV}, \\
\sin\theta_{12}&=&0.22517(68),\hs \sin\theta_{23}=0.04189^{+0.00081}_{-0.00069},\hs
\sin\theta_{13}=0.003763^{+0.000088}_{-0.000083}, \eea
and $J=\left(3.16^{+0.13}_{-0.11}\right)\times10^{-5}$, where $J$ denotes the Jarlskog invariant. 

A representative benchmark reproducing the central values of these observables is obtained for $\La=90$~TeV, $\epsilon=0.155453$, and $(v_1,v_2,v_3)\simeq(1,124.712,212.042)$~GeV, with $M\simeq409.383$~TeV. The characteristic mass scales satisfy $w_1:w_2:w_3\simeq1:3.01:212$. The fundamental Yukawa matrices are
\bea
h^u&\simeq&10^{-3}\begin{pmatrix}
0.295941-0.863074i & 50.8834-23.6692i & -776.580+285.828i\\
-0.829483+0.497476i & 64.1179-203.312i & -276.523-260.006i\\
0.396610+1.07318i & 182.679+51.8012i & -55.7487+389.191i
\end{pmatrix},\\
h^d&\simeq&10^{-3}\begin{pmatrix}
0.438420-1.69154i & 6.14247-4.71268i & 13.9238-5.08341i\\
-1.99605+1.69349i & 2.83730-15.0161i & 4.80136+5.15950i\\
0.283115+2.11928i & 16.7982+7.39292i & 0.494098-7.19475i
\end{pmatrix},\\
h^e&\simeq&10^{-3}\begin{pmatrix}
0.032469-0.599134i & 6.80816+18.9316i & 0.628654+8.68728i\\
0.226584+0.0040581i & 38.3185+1.46156i & -2.34078-17.2462i\\
0.0890309-0.241378i & -14.7923-15.3826i & 22.9432-17.3265i
\end{pmatrix}.
\eea
The Yukawa vectors associated with the dimension-five operators are
\be
(h^{\prime u}_3,h^{\prime d}_3,h^{\prime e}_3)
\simeq\begin{pmatrix}
-1.38471+0.509656i & -0.314326+0.114757i & -0.00456772-0.0631207i\\
-0.475186-0.446801i & -0.108389-0.116474i & 0.0170078+0.125309i\\
-0.102015+0.712180i & -0.0111541+0.162420i & -0.166702+0.125893i
\end{pmatrix}.
\ee
All numerical calculations use the unrounded Yukawa couplings. The hierarchy ratio $\mathcal R_f=\max\{|h^f_{ai}|,|h^{\prime f}_{a3}|\}/\min\{|h^f_{ai}|,|h^{\prime f}_{a3}|\}$ is $(\mathcal R_u,\mathcal R_d,\mathcal R_e)\simeq(1617,191,922)$, compared with mass ratios $m_t/m_u\simeq1.39\times10^5$, $m_b/m_d\simeq1.06\times10^3$, and $m_\tau/m_e\simeq3.58\times10^3$. The maximal Yukawa magnitude at this point is approximately 1.48. Thus, the mechanism alleviates, but does not eliminate, the Yukawa hierarchy.

\subsection{Neutral fermions}

\begin{figure}[h]
\centering
\includegraphics[scale=1]{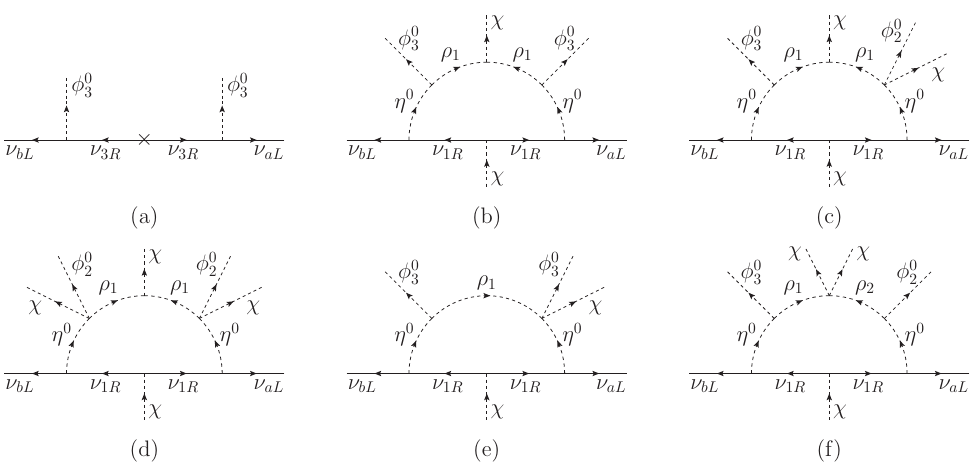}
\caption{\label{Plotneu}Tree-level type-I seesaw (a) and representative one-loop scotogenic diagrams (b--f) contributing to the light-neutrino mass matrix.}
\end{figure}

The light-neutrino masses arise from a tree-level type-I seesaw mechanism and a one-loop scotogenic mechanism, distinguished by the residual parity $P_R$. The relevant renormalizable interactions are\footnote{The gauge symmetry also permits the Yukawa interactions $y_{13}\overline{\nu}_{1R}^c\nu_{3R}\rho_1^*+y_{23}\overline{\nu}_{2R}^c\nu_{3R}\rho_1+\mathrm{H.c.}$, which leave the tree-level neutral-fermion mass matrix unchanged owing to $\langle\rho_1\rangle=0$. We assume their contributions to the observables considered here to be negligible and defer the investigation of their potential implications for leptogenesis and DM phenomenology to future work.}
\bea
\mathcal{L}&\supset&h_{a3}\bar l_{aL}\tilde\phi_3\nu_{3R}
+h_{a1}\bar l_{aL}\tilde\eta\nu_{1R}
-\fr12M_3\bar\nu_{3R}^c\nu_{3R}\crn
&&-M_{12}\bar\nu_{1R}^c\nu_{2R}
+\fr12f_1\bar\nu_{1R}^c\nu_{1R}\chi^*
+\fr12f_2\bar\nu_{2R}^c\nu_{2R}\chi+\mathrm{H.c.},
\label{neutrinoYukawa}
\eea
where $a=1,2,3$. Only the $P_R$-even right-handed neutrino $\nu_{3R}$ develops a Dirac mass coupling to the active neutrinos, whereas the $P_R$-odd right-handed neutrinos $\nu_{1,2R}$ participate in radiative neutrino-mass generation. The tree-level seesaw diagram and representative one-loop scotogenic diagrams are shown in Fig.~\ref{Plotneu}. All scalar and Majorana fermion mixing effects are included in the following mass-eigenstate calculation.

With $m_D=-v_3h_3/\sqrt2$ and $h_i=(h_{1i},h_{2i},h_{3i})^T$, the tree-level mass matrix in the $(\nu_L,\nu_{3R}^c)$ basis is $\mathcal M_\nu^{\rm tree}=\left(\begin{smallmatrix}0_{3\times3}&m_D\\m_D^T&M_3\end{smallmatrix}\right)$. For $|M_3|\gg\|m_D\|$, $M_\nu^{\rm tree}=-m_DM_3^{-1}m_D^T=-v_3^2h_3h_3^T/(2M_3)$ has rank one. The Majorana mass matrix of the $P_R$-odd right-handed neutrinos is
\be
M_N=\begin{pmatrix}
M_{11}&M_{12}\\
M_{12}&M_{22}
\end{pmatrix},\hs
M_{11}=-\fr{f_1\La}{\sqrt2},\hs
M_{22}=-\fr{f_2\La}{\sqrt2}.
\label{MNodd}
\ee
It is diagonalized by a Takagi transformation,
\be
U_N^TM_NU_N=\mathrm{diag}(M_{N_1},M_{N_2}),\hs
\nu_{iR}=\sum_{k=1}^2(U_N)_{ik}N_{kR},
\label{Nrotation}
\ee
where $M_{N_k}\geq0$. The inert-doublet Yukawa interactions in the mass basis are
\be
\mathcal L\supset\sum_{a=1}^3\sum_{k=1}^2
Y_{ak}\bar l_{aL}\tilde\eta N_{kR}+\mathrm{H.c.},\hs
Y_{ak}=h_{a1}(U_N)_{1k}.
\label{neutrinoYukawaMassBasis}
\ee

The neutral inert mass eigenstates $\mathcal R_j,\mathcal I_j$ have doublet projections $(O_R)_{1j},(O_I)_{1j}$, respectively. The scotogenic mass is $(M_\nu^{\rm loop})_{ab}=\mathcal F_Nh_{a1}h_{b1}$, where
\be
\mathcal F_N=\fr{1}{32\pi^2}\sum_{k=1}^2(U_N)_{1k}^2M_{N_k}\sum_{j=1}^3
[(O_R)_{1j}^2F_\nu(m_{\mathcal R_j}^2,M_{N_k}^2)-(O_I)_{1j}^2F_\nu(m_{\mathcal I_j}^2,M_{N_k}^2)],
\label{FNloop}
\ee
with $F_\nu(x,y)=x\ln(x/y)/(x-y)$. The complex phases of $U_N$ are retained in the Majorana loop amplitude. The relative minus sign originates from the different phases of the CP-even and CP-odd scalar Yukawa interactions. The radiative contribution vanishes when the CP-even and CP-odd scalar masses and their inert-doublet projections coincide pairwise.

Combining the tree-level and one-loop contributions, we obtain $M_\nu=-\fr{v_3^2}{2M_3}h_3h_3^T+\mathcal F_Nh_1h_1^T$. Since each contribution has rank at most one, the resulting neutrino mass matrix satisfies $\mathrm{rank}(M_\nu)\leq2$ and $\det M_\nu=0$. For linearly independent Yukawa vectors $h_1$ and $h_3$ and nonvanishing coefficients, two light neutrinos acquire nonzero masses, while the remaining one is massless at this order. Both normal ordering (NO), with $m_1=0$, and inverted ordering (IO), with $m_3=0$, are possible. The complex symmetric neutrino mass matrix is diagonalized according to $U_\nu^\dagger M_\nu U_\nu^*=\mathrm{diag}(m_1,m_2,m_3)$, where $m_i\geq0$. The physical lepton mixing matrix is $U_{\rm PMNS}=V_{eL}^\dagger U_\nu$, where $V_{eL}$ diagonalizes the charged-lepton mass matrix from the left. The neutrino mass-squared differences and leptonic mixing angles are
\bea
\Delta m_{21}^2&=&m_2^2-m_1^2,\hs \Delta m_{31}^2=m_3^2-m_1^2,
\label{neutrinoMassSplittings}\\
s_{13}^2&=&|(U_{\rm PMNS})_{e3}|^2,\hs s_{12}^2=\fr{|(U_{\rm PMNS})_{e2}|^2}{1-s_{13}^2},\hs
s_{23}^2=\fr{|(U_{\rm PMNS})_{\mu3}|^2}{1-s_{13}^2}.
\label{neutrinoMixingAngles}
\eea
The leptonic Jarlskog invariant is $J_{\rm CP}^{\ell}=\mathrm{Im}[(U_{\rm PMNS})_{e1}(U_{\rm PMNS})_{\mu2}(U_{\rm PMNS})_{e2}^*(U_{\rm PMNS})_{\mu1}^*]$.

We note that the gauge symmetry also allows dimension-five interactions, such as $\mathcal L\supset
\fr{h'_{a3}}{M}\bar l_{aL}\tilde\phi_2\chi^*\nu_{3R}
+\fr{h_{a2}}{M}\bar l_{aL}\tilde\eta\chi\nu_{2R}
+\mathrm{H.c}$. The former modifies the Dirac mass vector without changing the rank-one structure of the tree-level seesaw contribution, whereas the latter introduces an independent Yukawa vector into the scotogenic contribution. Other dimension-five operators, including Weinberg operators and those involving the inert singlets, may also contribute to neutrino masses. Consequently, the full light-neutrino mass matrix can have rank three, allowing the lightest neutrino to acquire a nonzero mass. For simplicity, we neglect independent higher-dimensional contributions and restrict our analysis to the renormalizable interactions in Eq.~(\ref{neutrinoYukawa}). In particular, parametrizing an independent Weinberg contribution as $\delta M_\nu=c_Wv_3^2/(2M)$, requiring its spectral norm to be below $10\%$ of the solar neutrino mass scale implies $\|c_W\|_2\lesssim1.6\times10^{-11}$ for the representative benchmark. Such a suppression requires additional UV dynamics.

For the representative benchmark, we take $f_1=-0.00759723$, $f_2=-0.0486852$, $M_{12}=113.187$~GeV, and $M_3=32.1915$~TeV. The resulting Majorana masses are $M_{N_1}\simeq478.594$~GeV and $M_{N_2}\simeq3.10320$~TeV. Using the tree-level inert spectrum, the scotogenic and seesaw coefficients are $\mathcal F_N\simeq8.68807\times10^{-4}$~GeV and $-v_3^2/(2M_3)\simeq-0.698350$~GeV, respectively. For normal ordering we use $\Delta m_{21}^2=7.49\times10^{-5}$~eV$^2$, $\Delta m_{31}^2=2.513\times10^{-3}$~eV$^2$, $s_{12}^2=0.308$, $s_{23}^2=0.470$, $s_{13}^2=0.02215$, and $\delta_{\rm CP}=212^\circ$~\cite{Esteban:2024eli}. With vanishing Majorana phases, $h_{a1}=\sqrt{m_2/\mathcal F_N}(U_\nu)_{a2}$ and $h_{a3}=-i\sqrt{2M_3m_3}(U_\nu)_{a3}/v_3$, where $U_\nu=V_{eL}U_{\rm PMNS}$. The reconstructed Yukawa vectors are
\be
h_\nu\simeq10^{-6}
\begin{pmatrix}
-8.47650+34.4519i & -4.75334+1.46244i\\
-75.6542-30.1437i & 2.66945+3.76441i\\
43.9975+11.6004i & 4.47953+2.38480i
\end{pmatrix}.
\label{neutrinoBenchmarkYukawa}
\ee
The resulting light-neutrino masses are $(m_1,m_2,m_3)\simeq(0,8.65448,50.1298)$~meV, with $\sum_i m_i\simeq58.7843$~meV and $J_{\rm CP}^{\ell}\simeq-0.0177699$. The reconstructed Yukawa magnitudes range from $4.61\times10^{-6}$ to $8.14\times10^{-5}$ ($\mathcal R_\nu\simeq17.65$). Their reconstruction from oscillation data demonstrates consistency rather than an independent prediction. Using the loop-matched inert spectrum instead requires a modest readjustment of the scotogenic Yukawa couplings while preserving the fitted neutrino masses.

\section{\label{95GeV}The 95 GeV excesses}
\subsection{Theoretical framework and signal strengths}
We identify two of the four CP-even mass eigenstates with the observed Higgs boson $h_{125}$ and an additional scalar $h_{95}$, with masses $m_{h_{125}}\simeq125$ GeV and $m_{h_{95}}\simeq95$ GeV, respectively. No assumption is made about the doublet or singlet composition of $h_{95}$. Given the VEV hierarchy $v_1\ll v_2,v_3$, the normalized gauge-boson coupling $\kappa_V^i$ is predominantly determined by the $S_2$ and $S_3$ components of $h_i$. The orthogonality of the scalar mixing matrix implies the sum rule $\sum_{i=1}^4(\kappa_V^i)^2=1$, and hence $(\kappa_V^{95})^2+(\kappa_V^{125})^2\leq1$. Consequently, an appreciable coupling of $h_{95}$ to the weak gauge bosons necessarily implies a departure of the corresponding $h_{125}$ coupling from its SM value.

The fermionic couplings exhibit a different structure owing to the presence of higher-dimensional Yukawa operators. Using the Yukawa interactions introduced in Sec.~\ref{fermionmass}, the coupling matrices of the CP-even interaction eigenstates are obtained as
\bea
Y_{S_1}^f&=&-\frac{1}{\sqrt2}(h_1^f,0,0),\hs
Y_{S_2}^f=-\frac{1}{\sqrt2}(0,\epsilon^2h_2^f,\epsilon h_3^{\prime f}),\\
Y_{S_3}^f&=&-\frac{1}{\sqrt2}(0,0,h_3^f),\hs
Y_{S_\chi}^f=-\frac{1}{\sqrt2\La}(0,2\epsilon^2v_2h_2^f,\epsilon v_2h_3^{\prime f}),
\eea
where $f=u,d,e$. In the fermion mass basis, defined by $V_L^{f\dagger}M_fV_R^f=\hat M_f$, the Yukawa coupling matrix of $h_i$ is
\be
Y_i^f=V_L^{f\dagger}\left(O_{1i}Y_{S_1}^f+O_{2i}Y_{S_2}^f+O_{3i}Y_{S_3}^f+O_{\chi i}Y_{S_\chi}^f\right)V_R^f.
\label{Yf95}
\ee
The corresponding interaction is given by $\mathcal L\supset-h_i\bar f_LY_i^f f_R+\text{H.c.}$

For later convenience, we introduce
\bea
D_i&=&{\rm diag}\left(\frac{O_{1i}}{v_1},\frac{O_{2i}}{v_2}+\frac{2O_{\chi i}}{\La},\frac{O_{3i}}{v_3}\right),\\
T_f&=&-\frac{\epsilon v_2}{\sqrt2}(0,0,h_3^{\prime f}),\hs
\Delta_i=\frac{O_{2i}}{v_2}+\frac{O_{\chi i}}{\La}-\frac{O_{3i}}{v_3}.
\eea
The Yukawa matrix can equivalently be written as $Y_i^f=\hat M_fV_R^{f\dagger}D_iV_R^f+\Delta_iV_L^{f\dagger}T_fV_R^f$. Defining $K_f^i=v\hat M_f^{-1}Y_i^f$, we obtain
\be
K_f^i=vV_R^{f\dagger}D_iV_R^f+v\Delta_i\hat M_f^{-1}V_L^{f\dagger}T_fV_R^f.
\label{Kf95}
\ee
Unlike in a minimal singlet extension, the fermionic and gauge couplings are not generally rescaled by a common mixing factor. The small VEV $v_1$ enhances the sensitivity to the $S_1$ component of $h_i$, whereas higher-dimensional Yukawa operators introduce direct couplings of $S_\chi$ to charged fermions. The dimension-five contribution to the third column of $M_f$ introduces an additional source of Yukawa misalignment. Writing $\kappa_{f_a}^i={\rm Re}(K_f^i)_{aa}$ and $\tilde\kappa_{f_a}^i={\rm Im}(K_f^i)_{aa}$, the diagonal interaction is $-(m_{f_a}/v)h_i\bar f_a(\kappa_{f_a}^i+i\tilde\kappa_{f_a}^i\gamma_5)f_a$. Complex Yukawas can induce pseudoscalar couplings even for a tree-level CP-conserving potential; loop-induced scalar-pseudoscalar mixing is neglected.

The flavor-diagonal fermionic partial widths are given at tree level by
\be
\Gamma(h_i\to f_a\bar f_a)=N_c^f\frac{m_{f_a}^2m_{h_i}}{8\pi v^2}\left[(\kappa_{f_a}^i)^2\beta_{ia}^3+(\tilde\kappa_{f_a}^i)^2\beta_{ia}\right],
\label{Gammaff95}
\ee
with $\beta_{ia}=(1-4m_{f_a}^2/m_{h_i}^2)^{1/2}$ and $N_c^f=3$ (quarks) or $1$ (leptons). Thus the SM partial-width modifier is $R_{f_a}^i=(\kappa_{f_a}^i)^2+(\tilde\kappa_{f_a}^i)^2/\beta_{ia}^2$. For $a\neq b$,
\bea
\Gamma(h_i\to f_a\bar f_b)&=&\frac{N_c^f m_{h_i}}{16\pi}\lambda^{1/2}(1,r_a,r_b)\crn
&&\times \{(|(Y_i^f)_{ab}|^2+|(Y_i^f)_{ba}|^2)(1-r_a-r_b)-4\sqrt{r_ar_b}\,{\rm Re}[(Y_i^f)_{ab}(Y_i^f)_{ba}]\},
\label{GammaFCNC95}
\eea
where $r_a=m_{f_a}^2/m_{h_i}^2$, $r_b=m_{f_b}^2/m_{h_i}^2$, and $\lambda(x,y,z)=x^2+y^2+z^2-2xy-2xz-2yz$. Only kinematically allowed decay channels are included, and the total flavor-changing decay width is given by $\Gamma_{\rm FCNC}(h_i)=2\sum_f\sum_{a<b}\Gamma(h_i\to f_a\bar f_b)$. In the numerical analysis, the flavor-diagonal partial widths are obtained by rescaling the corresponding SM reference widths, while the flavor-changing contributions are evaluated at tree level.

At LO, the gluon-fusion modifier is $(\kappa_g^i)^2=(|\mathcal A_{gg}^{S,i}|^2+|\mathcal A_{gg}^{P,i}|^2)/|\mathcal A_{gg}^{\rm SM}|^2$, with
\be
\mathcal A_{gg}^{S,i}=\sum_q\kappa_q^i A_{1/2}(\tau_q),\hs
\mathcal A_{gg}^{P,i}=\sum_q\tilde\kappa_q^i\tilde A_{1/2}(\tau_q),\hs
\mathcal A_{gg}^{\rm SM}=\sum_q A_{1/2}(\tau_q).
\ee
Here $\tau_q=m_{h_i}^2/(4m_q^2)$, $q=u,d,s,c,b,t$, $A_{1/2}(\tau)=2[\tau+(\tau-1)f(\tau)]/\tau^2$, and $\tilde A_{1/2}(\tau)=2f(\tau)/\tau$, where
\be
f(\tau)=\begin{cases}\arcsin^2\sqrt{\tau},&\tau\leq1,\\[2mm]
-\dfrac14\left[\ln\dfrac{1+\sqrt{1-\tau^{-1}}}{1-\sqrt{1-\tau^{-1}}}-i\pi\right]^2,&\tau>1.
\end{cases}
\ee
While the top-quark loop dominates in the SM, the family-dependent Yukawa structure may modify the relative contributions of the quark loops.

The diphoton decay receives contributions from the $W$ boson, charged fermions, and physical charged scalars. The latter consist of the two $P_R$-even charged Higgs bosons $H_{1,2}^\pm$ and the $P_R$-odd charged scalar $\eta^\pm$. Their trilinear couplings are defined through
\be
\mathcal L\supset-g_{h_iC^+C^-}h_iC^+C^-,\hs C=H_1,H_2,\eta.
\ee
For the inert charged scalar, the coupling follows directly from the scalar potential,
\be
g_{h_i\eta^+\eta^-}=\la_{29}v_1O_{1i}+\la_{25}v_2O_{2i}+\la_{21}v_3O_{3i}+\la_{33}\La O_{\chi i}.
\label{gh95eta}
\ee
In particular, the singlet contribution proportional to $\la_{33}\La O_{\chi i}$ can be significant even when the doublet components of $h_i$ are small.

For the $P_R$-even charged scalars, the trilinear couplings are described by the symmetric matrix $\mathcal G_i^C=(g_{ab})$ in the basis $(\phi_1^\pm,\phi_2^\pm,\phi_3^\pm)$. Its independent entries are
\bea
g_{11}&=&2\la_1v_1O_{1i}+\la_{10}v_2O_{2i}+\la_5v_3O_{3i}+\la_{13}\La O_{\chi i},\\
g_{22}&=&\la_{10}v_1O_{1i}+2\la_2v_2O_{2i}+\la_6v_3O_{3i}+\la_{11}\La O_{\chi i},\\
g_{33}&=&\la_5v_1O_{1i}+\la_6v_2O_{2i}+2\la_3v_3O_{3i}+\la_7\La O_{\chi i},\\
g_{12}&=&\frac{\la_{12}}2(v_2O_{1i}+v_1O_{2i}),\\
g_{13}&=&\frac{\la_8}{2}(v_3O_{1i}+v_1O_{3i})+\frac{3\mu_{31}^2}{\La}O_{\chi i},\\
g_{23}&=&\frac{\la_9}2(v_3O_{2i}+v_2O_{3i})+\frac{\tilde{\mu}_1}{\sqrt2}O_{\chi i}.
\label{Gcharged95}
\eea
For $\Phi^\pm=O_C(G_W^\pm,H_1^\pm,H_2^\pm)^T$, the physical couplings are $g_{h_iH_a^+H_a^-}=(O_C^T\mathcal G_i^CO_C)_{a+1,a+1}$ ($a=1,2$).

The diphoton width is~\cite{Djouadi:2005gj}
\be
\Gamma(h_i\to\gamma\gamma)=\frac{\alpha^2m_{h_i}^3}{256\pi^3v^2}\left(|\mathcal A_{\gamma\gamma}^{S,i}|^2+|\mathcal A_{\gamma\gamma}^{P,i}|^2\right),
\ee
where
\bea
\mathcal A_{\gamma\gamma}^{S,i}&=&\kappa_V^i A_1(\tau_W)+\sum_fN_c^fQ_f^2\kappa_f^i A_{1/2}(\tau_f)+\sum_C\frac{g_{h_iC^+C^-}v}{2m_{C^\pm}^2}A_0(\tau_{C^\pm}),\\
\mathcal A_{\gamma\gamma}^{P,i}&=&\sum_fN_c^fQ_f^2\tilde\kappa_f^i\tilde A_{1/2}(\tau_f).
\label{Agammagamma95}
\eea
Here $Q_f$ denotes electric charge, $\tau_X=m_{h_i}^2/(4m_X^2)$, $A_1(\tau)=-[2\tau^2+3\tau+3(2\tau-1)f(\tau)]/\tau^2$, and $A_0(\tau)=-[\tau-f(\tau)]/\tau^2$. The scalar amplitudes interfere, while the pseudoscalar ones contribute incoherently. The diphoton modifier is
\be
(\kappa_\gamma^i)^2=\frac{|\mathcal A_{\gamma\gamma}^{S,i}|^2+|\mathcal A_{\gamma\gamma}^{P,i}|^2}{|A_1(\tau_W)+\sum_fN_c^fQ_f^2A_{1/2}(\tau_f)|^2}.
\ee
The total-width modifier $(\kappa_H^i)^2=\Gamma_{\rm tot}(h_i)/\Gamma_{\rm tot}^{\rm SM}(m_{h_i})$ is
\be
(\kappa_H^i)^2=\sum_X R_X^i{\rm BR}_{\rm SM}(h\to X)+\frac{\Gamma_{\rm FCNC}(h_i)+\Gamma_{\rm new}(h_i)}{\Gamma_{\rm tot}^{\rm SM}(m_{h_i})},
\label{kappaH95}
\ee
where $R_X^i=\Gamma(h_i\to X)/\Gamma_{\rm SM}(h\to X)$, in particular $R_{VV^*}^i=(\kappa_V^i)^2$, $R_{gg}^i=(\kappa_g^i)^2$, and $R_{\gamma\gamma}^i=(\kappa_\gamma^i)^2$. In the numerical analysis, we use fixed SM reference branching fractions at 95 and 125 GeV, with total widths of 2.50 and 4.07 MeV, respectively. Here, $\Gamma_{\rm new}$ denotes other nonstandard decay channels.

Neglecting heavy-$Z'$ effects in LEP Higgsstrahlung and assuming gluon-fusion dominance and narrow widths at the LHC, the signals are
\be
\mu_{bb}^{95}=\frac{(\kappa_V^{95})^2R_b^{95}}{(\kappa_H^{95})^2},\hs
\mu_{\gamma\gamma}^{95}\simeq\frac{(\kappa_g^{95})^2(\kappa_\gamma^{95})^2}{(\kappa_H^{95})^2},\hs
\mu_{\tau\tau}^{95}\simeq\frac{(\kappa_g^{95})^2R_\tau^{95}}{(\kappa_H^{95})^2}.
\ee
The upper limit $\sigma(pp\to t\bar th_{95})\mathrm{BR}(h_{95}\to\tau^+\tau^-)<0.050$~pb, derived from ATLAS data in Ref.~\cite{Iguro:2022dok}, restricts the ditau signal. Neglecting the pseudoscalar top coupling, the associated-production rate is $\sigma_{\rm SM}(pp\to t\bar th){\rm BR}_{\rm SM}(h\to\tau^+\tau^-)(\kappa_t^{95})^2R_\tau^{95}/(\kappa_H^{95})^2$. Using $\sigma_{\rm SM}(pp\to t\bar th)\simeq1.057$~pb at $\sqrt{s}=13$~TeV and $m_h=95$~GeV, obtained from Ref.~\cite{Iguro:2022dok}, and adopting ${\rm BR}_{\rm SM}(h\to\tau^+\tau^-)\simeq0.082$ as in our numerical analysis, we obtain
\be
\mu_{\tau\tau}^{95}\lesssim
0.577\frac{(\kappa_g^{95})^2}{(\kappa_t^{95})^2}.
\label{mutautau95constraint}
\ee
Accommodating the ditau excess within $1\sigma$ requires $(\kappa_g^{95})^2/(\kappa_t^{95})^2\gtrsim1.21$. The ratios of the three signal strengths are independent of the total width, and dimension-five Yukawa interactions permit independent variations of the bottom and tau couplings relative to the gauge and top couplings. At the best-fit point below, the gluon-fusion and top-associated production modifiers are approximately 0.1411 and 0.1362, respectively, limiting the ditau signal to about 0.60, below the $1\sigma$ lower boundary of 0.70.

\subsection{Numerical analysis}

We investigate the parameter space through a multistage numerical exploration based on an inverse reconstruction of the scalar potential. We identify $h_1\equiv h_{95}$ and $h_2\equiv h_{125}$, with their masses varied around 95.4 GeV and 125.09 GeV, respectively. Introducing $t_\beta=v_2/v_3$, the electroweak VEVs satisfy $v_3=\sqrt{(v^2-v_1^2)/(1+t_\beta^2)}$ and $v_2=t_\beta v_3$, where $v=246$ GeV.

The initial exploration covers $\La\in[30,240]$~TeV, $g_Rr\in[0.005,0.15]$, $t_\beta\in[0.45,0.62]$, $\epsilon\in[0.14,0.20]$, and $\mu_1\in[3,5]$~TeV. The two light Higgs masses are varied within $m_{h_1}\in[94.4,96.4]$~GeV and $m_{h_2}\in[124.61,125.57]$~GeV. The radiatively generated parameter $\mu_{31}^2$ is determined from Eq.~(\ref{mu31}), and the dependent scalar-potential parameters are reconstructed from the Higgs masses and the vacuum stationary conditions.

Motivated by the leptonic pion and kaon constraints, we perform a targeted exploration around eight distinct scalar seeds, taking $v_1\in\{0.1,0.2,0.3,0.5,0.75,1\}$~GeV and $\La\in\{30,40,50,60,70,80,90\}$ TeV. We target $v_1\sqrt{(M_C^2)_{11}}=700$ or $900$~GeV$^2$ by reconstructing $\la_{39}$ through the radiative matching condition and vary the rescaled trilinear coupling $\tilde\mu_1$ by factors of $1$, $4$, $16$, and $64$. Of the 2688 initial trials, 42 configurations satisfy the scalar-spectrum, boundedness-from-below, tree-level vacuum, and pion and kaon constraints. Subsequent variations of the active quartic, portal, and inert self-couplings improve the radiative and vacuum properties. Throughout the refined exploration, we require $|\la_i|\leq2$ and impose the theoretical conditions discussed in Appendices~\ref{condition1} and~\ref{condition2}.

Keeping the charged-fermion mass matrices and their diagonalization matrices fixed, we reconstruct the Yukawa interactions subject to $|h^f_{ai}|,|h^{\prime f}_{a3}|<\sqrt{4\pi}$. In the down-quark and charged-lepton sectors, we vary the signed dimension-five contributions according to
\be
-\frac{\epsilon v_2}{\sqrt2}h^{\prime d}_{a3}=r_b(M_d)_{a3},\hs
-\frac{\epsilon v_2}{\sqrt2}h^{\prime e}_{a3}=r_\tau(M_e)_{a3}.
\ee
The corresponding renormalizable fractions are $1-r_b$ and $1-r_\tau$. In the up-quark sector, decompose the reference dimension-five mass vector into components parallel and orthogonal to the third column of $M_u$, denoted by $\mathbf d_{\parallel}$ and $\mathbf d_{\perp}$. We vary $s_u(\mathbf d_{\parallel}+a_u\mathbf d_{\perp})$, reconstructing the renormalizable Yukawa vector to keep the mass matrix fixed. Small $a_u$ suppresses misalignment.

To quantify the agreement with the Higgs measurements, we define
\be
\chi_{95}^2=\sum_{X=\gamma\gamma,b\bar b,\tau\tau}
\fr{(\mu_X^{95}-\mu_X^{\rm exp})^2}{(\sigma_X^{95})^2},\hs
\chi_{125}^2=\sum_{k=1}^{18}\fr{(\mu_k^{125}-\mu_k^{\rm exp})^2}{\sigma_k^2},\hs
\chi_{\rm tot}^2=\chi_{95}^2+\chi_{125}^2.
\ee
The experimental inputs for the 95 GeV signals are $\mu_{\gamma\gamma}^{\rm exp}=0.24^{+0.09}_{-0.08}$, $\mu_{b\bar b}^{\rm exp}=0.117\pm0.057$, and $\mu_{\tau\tau}^{\rm exp}=1.2\pm0.5$~\cite{Biekotter:2023oen,LEPWorkingGroupforHiggsbosonsearches:2003ing,CMS-PAS-HIG-21-001,CMS:2022goy}, while the 18 CMS measurements~\cite{CMS:2022dwd} entering $\chi_{125}^2$ are listed in Table~\ref{tab:Higgs125signals}. For asymmetric uncertainties, we use the lower or upper uncertainty depending on whether the prediction lies below or above the experimental central value. Neglecting experimental correlations, we adopt $\chi_{125}^2<28.87$ as a screening criterion, corresponding to the 95th percentile of a chi-square distribution with 18 degrees of freedom, together with the top-associated production bound. At least two of the three 95 GeV signals must lie within their individual $1\sigma$ intervals and all three within $2\sigma$.

A local scan of 5000 Yukawa configurations at the selected scalar and gauge benchmark explores $s_u\in[0.75,0.90]$, $r_b\in[1.65,1.95]$, $r_\tau\in[-2,-1.45]$, and $a_u\in[0.02,0.08]$. Of these, 3817 pass the preliminary Higgs and flavor proxy selection; 1611 are evaluated with further flavor and vacuum tests. The adopted one-loop vacuum screening and local-minimum conditions leave 692 configurations, with $s_u\in[0.8517,0.8999]$, $r_b\in[1.6505,1.9490]$, $r_\tau\in[-1.9996,-1.4514]$, and $a_u\in[0.0201,0.0797]$.

\begin{figure}[t]
\bc
\includegraphics[width=\textwidth]{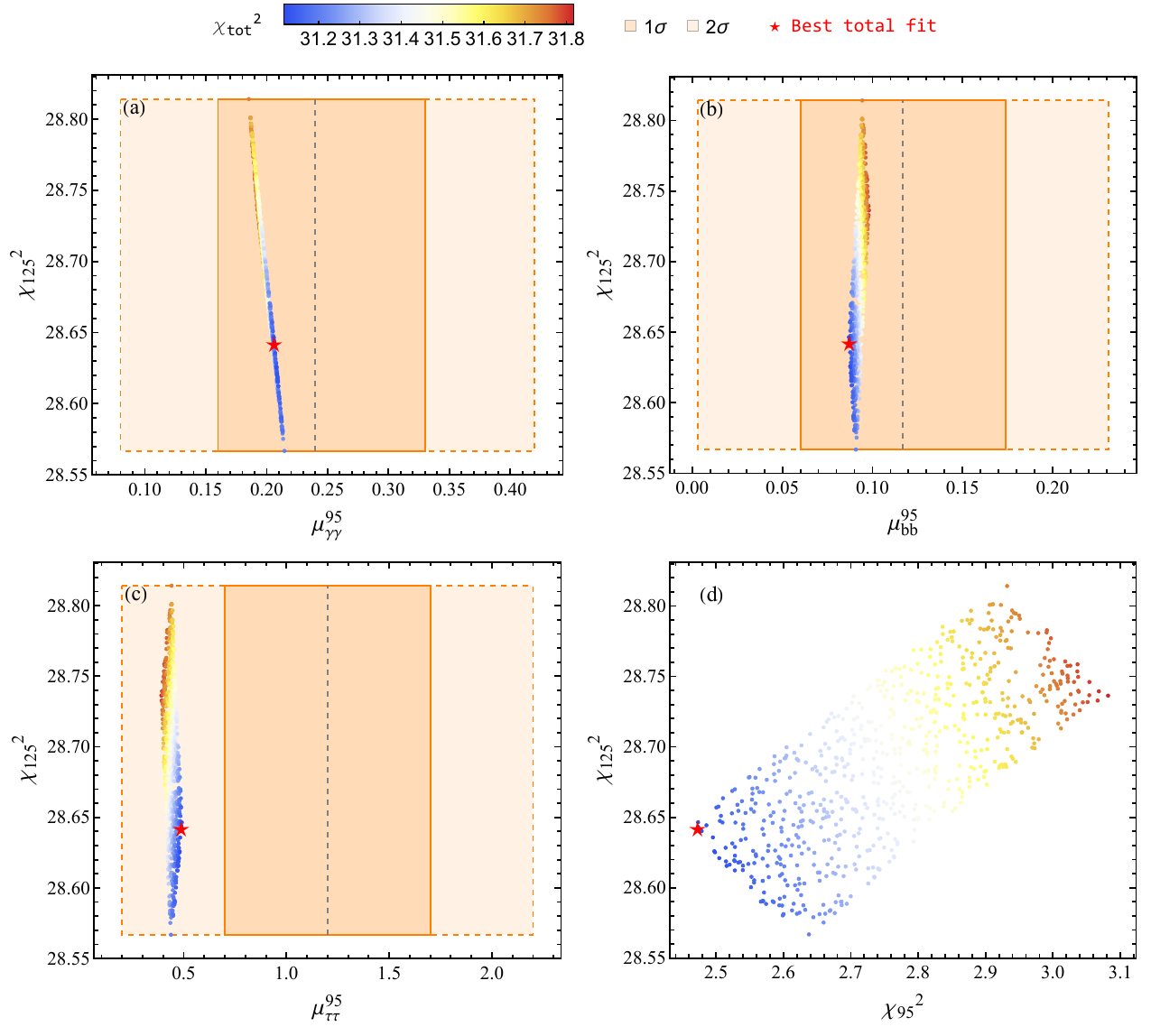}
\ec
\caption{Correlations of $\chi_{125}^2$ with the 95 GeV signal strengths (a)--(c) and $\chi_{95}^2$ (d) for the 692 configurations surviving the adopted numerical constraints. The shaded regions indicate the individual experimental $1\sigma$ and $2\sigma$ intervals. The color scale represents $\chi_{\rm tot}^2$, and the red star denotes its minimum within the selected sample.}
\label{fig:95correlations}
\end{figure}

As shown in Fig.~\ref{fig:95correlations}, the resulting signal strengths span the intervals
\be
\mu_{\gamma\gamma}^{95}\in[0.1854,0.2146],\hs
\mu_{b\bar b}^{95}\in[0.0870,0.0980],\hs
\mu_{\tau\tau}^{95}\in[0.3909,0.4905].
\label{95allowedranges}
\ee
All these configurations accommodate the diphoton and bottom-quark excesses within their individual $1\sigma$ intervals and the ditau excess within its $2\sigma$ interval. The corresponding chi-square ranges are $\chi_{95}^2\in[2.473,3.082]$ and $\chi_{125}^2\in[28.567,28.814]$. The configuration minimizing $\chi_{\rm tot}^2$ in this sample gives
\be
(\mu_{\gamma\gamma}^{95},\mu_{b\bar b}^{95},\mu_{\tau\tau}^{95})
=(0.2062,0.0872,0.4893),\hs
(\chi_{95}^2,\chi_{125}^2,\chi_{\rm tot}^2)
=(2.474,28.643,31.117),
\ee
with $\sigma(pp\to t\bar th_{95}){\rm BR}(h_{95}\to\tau^+\tau^-)\simeq0.0409$ pb.

\begin{table}[h]
\bc
\begin{tabular}{lcc|lcc}
\hline\hline
Channel & CMS & Model & Channel & CMS & Model\\
\hline
$ggF,\gamma\gamma$ & $1.08^{+0.12}_{-0.11}$ & $0.828$ & $WH,WW$ & $2.41^{+0.72}_{-0.70}$ & $0.880$\\
$VBF,\gamma\gamma$ & $1.00^{+0.35}_{-0.32}$ & $0.825$ & $ZH,WW$ & $1.76^{+0.75}_{-0.67}$ & $0.880$\\
$WH,\gamma\gamma$ & $1.43^{+0.54}_{-0.47}$ & $0.825$ & $t\bar th,WW$ & $1.44\pm0.32$ & $0.883$\\
$ZH,\gamma\gamma$ & $1.19^{+0.71}_{-0.62}$ & $0.825$ & $ggF,\tau\tau$ & $0.66\pm0.21$ & $0.914$\\
$t\bar th,\gamma\gamma$ & $1.38^{+0.34}_{-0.29}$ & $0.827$ & $VBF,\tau\tau$ & $0.86^{+0.17}_{-0.16}$ & $0.911$\\
$ggF,ZZ$ & $0.93^{+0.14}_{-0.13}$ & $0.883$ & $WH,\tau\tau$ & $1.33^{+0.61}_{-0.57}$ & $0.911$\\
$VBF,ZZ$ & $0.32^{+0.48}_{-0.32}$ & $0.880$ & $ZH,\tau\tau$ & $1.89^{+0.65}_{-0.56}$ & $0.911$\\
$ggF,WW$ & $0.90^{+0.11}_{-0.10}$ & $0.883$ & $WH,b\bar b$ & $1.26^{+0.42}_{-0.41}$ & $0.859$\\
$VBF,WW$ & $0.73^{+0.28}_{-0.24}$ & $0.880$ & $ZH,b\bar b$ & $0.90^{+0.36}_{-0.34}$ & $0.859$\\
\hline\hline
\end{tabular}
\ec
\caption{CMS measurements of the 125 GeV Higgs signal strengths in 18 production and decay channels~\cite{CMS:2022dwd} and the corresponding predictions at the best-fit point.}
\label{tab:Higgs125signals}
\end{table}

The selected scalar and gauge benchmark has the VEVs and UV scale specified in Sec.~\ref{fermionmass}, with $t_\beta=0.58815$, $g_Rr=0.0291667$, $\mu_{31}^2=-2321.60$~GeV$^2$, and $C_5=-9.008\times10^{-12}$~GeV$^{-1}$. At the best-fit point, $(s_u,r_b,r_\tau,a_u)=(0.855964,1.93985,-1.97898,0.0360751)$. If the independent UV contribution is parametrized as $C_5^{\rm UV}=c_5^{\rm UV}/M$, using the same UV scale as in the Yukawa sector, keeping this contribution below $10\%$ of the radiative contribution requires $|c_5^{\rm UV}|\lesssim3.69\times10^{-7}$.

\begin{table}[t!]
\bc
\begin{tabular}{lc|lc|lc}
\hline\hline
$i$ & $\la_i$ & $i$ & $\la_i$ & $i$ & $\la_i$\\
\hline
1 & $0.148331$ & 16 & $1.86703$ & 30 & $0.119815$\\
2 & $1.93354$ & 17 & $0.293429$ & 31 & $0.0605154$\\
3 & $0.218606$ & 18 & $0.613715$ & 32 & $-0.130770$\\
4 & $6.44959\times10^{-7}$ & 19 & $0.529061$ & 33 & $-1.09579\times10^{-5}$\\
5 & $0.0261550$ & 20 & $-0.00814365$ & 34 & $1.94954\times10^{-3}$\\
6 & $-0.756156$ & 21 & $1.59134$ & 35 & $2.72030\times10^{-3}$\\
7 & $5.84427\times10^{-4}$ & 22 & $0.158157$ & 36 & $-2.18699\times10^{-3}$\\
8 & $0.0766083$ & 23 & $0.173322$ & 37 & $1.08858\times10^{-3}$\\
9 & $0.103476$ & 24 & $-0.0960560$ & 38 & $6.96890\times10^{-4}$\\
10 & $0.0592707$ & 25 & $-1.40000$ & 39 & $0.0746338$\\
11 & $-1.23850\times10^{-3}$ & 26 & $0.0569516$ & 40 & $3.74962\times10^{-4}$\\
12 & $0.0714321$ & 27 & $0.192692$ & 41 & $7.77546\times10^{-4}$\\
13 & $7.33802\times10^{-8}$ & 28 & $0.113862$ & 42 & $0.0287993$\\
14 & $1.64293$ & 29 & $1.35694$ & 43 & $-7.92184\times10^{-5}$\\
15 & $1.64411$ & & & &\\
\hline\hline
\end{tabular}
\ec
\caption{Quartic couplings of the representative benchmark with $\La=90$~TeV.}
\label{tab:benchmarkQuartics}
\end{table}

The complete set of quartic couplings is given in Table~\ref{tab:benchmarkQuartics}. The quadratic and trilinear parameters are
\bea
(\mu_1^2,\mu_2^2,\mu_3^2,\mu_4^2)&=&(4.88654\times10^5,5.42598\times10^6,-2.22450\times10^6,-5226.86)~\mathrm{GeV}^2,\\
(\mu_5^2,\mu_6^2,\mu_7^2)&=&(6.26917\times10^4,1.61122\times10^6,1.72483\times10^6)~\mathrm{GeV}^2,\\
(\tilde\mu_1,\tilde\mu_2,\tilde\mu_3,\tilde\mu_4,\tilde\mu_5)&=&(-3.93210,0.0505826,0.148854,35.9263,76.1200)~\mathrm{GeV}.
\eea
The physical tree-level scalar masses, in units of GeV, are
\bea
(m_{h_1},m_{h_2},m_{h_3},m_{h_4})&=&(95.238,125.325,701.625,798.830),\\
(m_{\mathcal A_1},m_{\mathcal A_2},m_{H_1^\pm},m_{H_2^\pm})
&=&(701.619,756.745,699.993,754.673),\\
(m_{\mathcal R_1},m_{\mathcal R_2},m_{\mathcal R_3})
&=&(204.629,2973.73,4241.22),\\
(m_{\mathcal I_1},m_{\mathcal I_2},m_{\mathcal I_3},m_{\eta^\pm})
&=&(204.330,1538.85,3913.78,207.847).
\eea
The CP-even scalar mixing matrix is
\be
O\simeq
\begin{pmatrix}
-0.001521 & -0.003884 & 0.999960 & 0.007889\\
-0.155365 & -0.469709 & -0.008916 & 0.868997\\
-0.327271 & -0.805561 & 0.000270 & -0.493929\\
0.932069 & -0.361152 & 0.000240 & -0.028565
\end{pmatrix}.
\label{benchmarkScalarMixing}
\ee
The $h_1$ and $h_2$ singlet fractions are approximately $86.9\%$ and $13.0\%$, respectively, with $(\kappa_V^1,\kappa_V^2,\kappa_V^3,\kappa_V^4)\simeq(-0.3609,-0.9325,-0.00022,0.0148)$. The states $h_3$, $\mathcal A_1$, and $H_1^\pm$ are predominantly associated with $\phi_1$, whereas $h_4$ is predominantly the doublet direction orthogonal to the electroweak vacuum. The lightest odd scalar is $\mathcal I_1$.

At the best-fit point, the charged-scalar contributions to the dimensionless diphoton amplitudes are
\bea
(\mathcal A_{H_1^\pm},\mathcal A_{H_2^\pm},\mathcal A_{\eta^\pm})_{h_{95}}
&=&(-0.000250,-0.005748,-0.082252),\\
(\mathcal A_{H_1^\pm},\mathcal A_{H_2^\pm},\mathcal A_{\eta^\pm})_{h_{125}}
&=&(-0.000668,-0.003392,-0.189071).
\eea
Dominated by $\eta^\pm$, these contributions interfere destructively, reducing the diphoton partial widths by $8.17\%$ and $6.21\%$, respectively. Thus, the interpretation relies on nonuniversal Higgs couplings. The local sample illustrates viability within the adopted approximations rather than mapping the full allowed parameter space.

\section{Flavor constraints}\label{sec:flavor}
The family-dependent $U(1)_R$ charges and nonaligned Yukawa interactions induce flavor-changing neutral currents mediated by neutral gauge bosons and scalars. In the fermion mass basis, the relevant interactions are
\be
\mathcal L_{\rm FCNC}=
-g_R(s_\xi Z_\mu+c_\xi Z'_\mu)\bar f_R\gamma^\mu Q_f f_R
-\sum_\varphi\varphi\bar f_LY_\varphi^f f_R+\mathrm{H.c.},
\ee
where only flavor-off-diagonal terms are understood, $\xi$ denotes the neutral gauge-boson mixing angle, $\varphi=h_{1,2,3,4},\mathcal A_{1,2}$, $Q_f=V_R^{f\dagger}X_fV_R^f$, and $X_u=-X_d=-X_e=r\,{\rm diag}(6,-6,0)$. The Hermitian conjugate applies only to the scalar interactions. The matrices $Y_\varphi^f$ are obtained from the Yukawa interactions and the corresponding scalar mixing matrices, as given in Eq.~(\ref{Yf95}) for the CP-even scalars and analogously derived for the CP-odd scalars. 

For the representative benchmark, the right-handed fermion mixing matrices are nearly diagonal, with the largest off-diagonal magnitudes being $3.68\times10^{-5}$, $1.44\times10^{-4}$, and $6.71\times10^{-4}$ in the up-quark, down-quark, and charged-lepton sectors, respectively. Together with the suppressed Yukawa misalignment, this accounts for the small flavor-changing neutral-mediator contributions despite the relatively light additional scalars.

Integrating out the neutral mediators generates the effective Hamiltonian
\bea
\mathcal H_{\rm eff}^{\Delta F=2}&=&C_{RR}(\bar f_a\gamma^\mu P_Rf_b)^2+C_{SLL}(\bar f_aP_Lf_b)^2\crn
&&+C_{SRR}(\bar f_aP_Rf_b)^2+C_{SLR}(\bar f_aP_Lf_b)(\bar f_aP_Rf_b)+\mathrm{H.c.},
\eea
with the matching contributions
\bea
C_{RR}^{Z}&=&\fr{g_R^2s_\xi^2(Q_f)_{ab}^2}{2m_Z^2},\hs
C_{RR}^{Z'}=\fr{g_R^2c_\xi^2(Q_f)_{ab}^2}{2m_{Z'}^2},\\
C_{SLL}^{\varphi}&=&-\fr{(Y_{\varphi,ba}^{f*})^2}{2m_\varphi^2},\hs
C_{SRR}^{\varphi}=-\fr{(Y_{\varphi,ab}^f)^2}{2m_\varphi^2},\hs C_{SLR}^{\varphi}=-\fr{Y_{\varphi,ab}^fY_{\varphi,ba}^{f*}}{m_\varphi^2}.
\eea
The tree-level Wilson coefficients are matched at the corresponding mediator masses and evolved to the hadronic scales using LO QCD running, including scalar--tensor and left--right operator mixing. For $P=K,D,B_d,B_s$, we define the NP mixing amplitude as $M_{12}^{P,\rm NP}=\langle P^0|\mathcal H_{\rm eff}^{\Delta F=2}|\bar P^0\rangle/(2m_P)$. To constrain the NP contributions, we use $\Delta m_P^{\rm NP}=2|M_{12}^{P,\rm NP}|$ and $|\epsilon_K^{\rm NP}|=\kappa_\epsilon|\operatorname{Im}M_{12}^{K,\rm NP}|/(\sqrt2\Delta m_K^{\rm exp})$, with $\kappa_\epsilon=0.94$.

In addition to the tree-level neutral-mediator contributions, we include the leading charged-Higgs box contributions. The vector-operator amplitudes are combined coherently with the tree-level amplitudes, while the remaining chiral contributions are treated through conservative estimates retaining their complex phases. In particular, the constraint from indirect CP violation in the kaon system is evaluated using the imaginary parts of the corresponding amplitudes. Using vacuum-insertion matrix elements~\cite{Gabbiani:1996hi}, we require the resulting NP estimates not to exceed the measured values.

\begin{table}[t]
\bc
\begin{tabular}{lccc}
\hline\hline
Observable & Experimental input & Maximum NP estimate & NP/Exp [\%]\\
\hline
$\Delta m_K$ & $3.484\times10^{-15}$ & $1.13\times10^{-18}$ & $0.0325$\\
$\Delta m_D$ & $6.40\times10^{-15}$ & $1.25\times10^{-18}$ & $0.0196$\\
$\Delta m_{B_d}$ & $3.334\times10^{-13}$ & $9.82\times10^{-15}$ & $2.9445$\\
$\Delta m_{B_s}$ & $1.1688\times10^{-11}$ & $1.57\times10^{-13}$ & $1.3443$\\
$|\epsilon_K|$ & $2.228\times10^{-3}$ & $1.05\times10^{-4}$ & $4.7214$\\
\hline\hline
\end{tabular}
\ec
\caption{Experimental inputs~\cite{ParticleDataGroup:2026aaa} and maximum NP estimates from neutral-mediator exchange and charged-Higgs box contributions over the 692 selected configurations. The mass splittings are given in GeV.}
\label{tab:mesonConstraints}
\end{table}

As shown in Table~\ref{tab:mesonConstraints}, all selected configurations satisfy the adopted neutral meson mixing constraints. The NP contributions to the mass splittings remain below $3\%$ of their measured values, while that to $|\epsilon_K|$ remains below $5\%$. These results indicate strong suppression of flavor-changing effects, although a complete matching of all charged-Higgs box operators is beyond the scope of the present analysis.

The charged Higgs bosons also contribute to leptonic meson decays and radiative $B$ decays. In particular, the smallness of $v_1$ enhances the charged-Higgs interactions with first-generation fermions, making the ratios $R_P=\Gamma(P\to e\nu)/\Gamma(P\to\mu\nu)$, with $P=\pi,K$, particularly relevant. For the selected configurations, we obtain
\be
\frac{R_\pi}{R_\pi^{\rm SM}}\simeq0.99520,\hs
\frac{R_K}{R_K^{\rm SM}}\simeq0.99854,
\ee
which differ from the adopted experimental values $0.9980\pm0.0020$ and $1.00444\pm0.00406$ by approximately $1.40\sigma$ and $1.45\sigma$, respectively. The pion constraint can be understood from the approximate relation
\be
\frac{R_\pi}{R_\pi^{\rm SM}}\simeq
\left(1-\frac{v^2m_\pi^2}{v_1^2m_{H_1^\pm}^2}\right)^2,
\ee
valid for a predominantly $\phi_1$-like charged Higgs boson with suppressed flavor mixing. For the selected benchmark, $v_1m_{H_1^\pm}\simeq700$ GeV$^2$, allowing this constraint to be satisfied despite the relatively light charged Higgs boson. The numerical results include both physical charged Higgs bosons and the full flavor structure.

For the radiative $B$ decays, we evaluate the charged-Higgs contributions to the electromagnetic and chromomagnetic dipole operators, including their chirality-flipped counterparts and leading-order QCD evolution. We adopt the SM predictions $(3.40\pm0.17)\times10^{-4}$ and $(1.73\pm0.22)\times10^{-5}$ for $B\to X_s\gamma$ and $B\to X_d\gamma$, respectively. Including the NP contributions, we obtain
\be
{\rm BR}(B\to X_s\gamma)\in[3.710,3.836]\times10^{-4},\hs
{\rm BR}(B\to X_d\gamma)\in[1.982,2.072]\times10^{-5}.
\ee
Compared with the experimental values $(3.49\pm0.19)\times10^{-4}$ and $(1.41\pm0.57)\times10^{-5}$, the maximal deviations are $1.36\sigma$ and $1.08\sigma$, respectively, after combining the theoretical and experimental uncertainties in quadrature. All 692 configurations thus satisfy the adopted radiative $B$-decay constraints within this approximation.

The neutral mediators also induce the charged-lepton flavor-violating decays $\ell_b^-\to\ell_a^-\ell_c^-\ell_d^+$. Their effective interactions are obtained by integrating out the neutral gauge bosons and scalars. Neglecting the final-state lepton masses, we obtain conservative upper bounds on the branching ratios by combining the individual contributions at the amplitude level. The radiative decays $\ell_b\to\ell_a\gamma$ are described by the dipole interaction~\cite{Crivellin:2018qmi}
\be
\mathcal L_{\rm dipole}=\fr{em_{\ell_b}}{2}
\bar\ell_a\sigma^{\mu\nu}(D_LP_L+D_RP_R)\ell_b F_{\mu\nu}
+\mathrm{H.c.},
\ee
The corresponding branching ratio is $\mathrm{BR}(\ell_b\to\ell_a\gamma)=\alpha_{\rm em}m_{\ell_b}^5(|D_L|^2+|D_R|^2)/(4\Gamma_{\ell_b})$. We include neutral scalar and gauge-boson loops, using the leading heavy-gauge-mass expansion, charged-Higgs loops in the light-neutrino massless limit, and scotogenic contributions~\cite{Toma:2013zsa}. Interference within each amplitude group is retained, while conservative upper estimates are obtained by combining different groups according to $\mathrm{BR}_{\rm upper}=(\sum_k\sqrt{\mathrm{BR}_k})^2$.
\begin{table}[t]
\bc
\begin{tabular}{lcc}
\hline\hline
Decay & Experimental upper limit & Model maximum\\
\hline
$\mu\to3e$ & $1.0\times10^{-12}$ & $9.30\times10^{-19}$\\
$\tau\to3e$ & $2.5\times10^{-8}$ & $1.93\times10^{-19}$\\
$\tau\to3\mu$ & $1.9\times10^{-8}$ & $1.79\times10^{-16}$\\
$\tau^-\to e^-\mu^-\mu^+$ & $2.4\times10^{-8}$ & $2.05\times10^{-20}$\\
$\tau^-\to\mu^-e^-e^+$ & $1.6\times10^{-8}$ & $9.88\times10^{-17}$\\
$\tau^-\to e^-e^-\mu^+$ & $1.5\times10^{-8}$ & $3.60\times10^{-29}$\\
$\tau^-\to\mu^-\mu^-e^+$ & $1.3\times10^{-8}$ & $6.80\times10^{-26}$\\
$\mu\to e\gamma$ & $1.5\times10^{-13}$ & $8.98\times10^{-23}$\\
$\tau\to e\gamma$ & $3.3\times10^{-8}$ & $8.09\times10^{-22}$\\
$\tau\to\mu\gamma$ & $4.2\times10^{-8}$ & $3.84\times10^{-18}$\\
\hline\hline
\end{tabular}
\ec
\caption{Experimental upper limits~\cite{ParticleDataGroup:2026aaa,HFLAV:2022esi} and maximum conservative estimates of the charged-lepton flavor-violating branching ratios over the 692 selected configurations.}
\label{tab:LFVconstraints}
\end{table}

As shown in Table~\ref{tab:LFVconstraints}, all selected configurations satisfy the adopted charged-lepton flavor-violation constraints. The most restrictive channel is $\mu\to3e$, whose predicted branching ratio remains approximately six orders of magnitude below the experimental limit. The radiative decay rates are also strongly suppressed owing to the small flavor-changing and neutrino Yukawa couplings.

Finally, flavor-changing top-quark and Higgs decays provide complementary probes of the nonaligned Yukawa interactions. Neglecting the light-fermion masses, we obtain
\bea
{\rm BR}(t\to qh_i)&\simeq& \frac{m_t(|Y_{i,q3}^u|^2+|Y_{i,3q}^u|^2)}{32\pi\Gamma_t}
\left(1-\frac{m_{h_i}^2}{m_t^2}\right)^2,\\
{\rm BR}(h_i\to\ell_a^\pm\ell_b^\mp)&\simeq& \frac{m_{h_i}(|Y_{i,ab}^e|^2+|Y_{i,ba}^e|^2)}{8\pi\Gamma_{h_i}},
\eea
where $q=u,c$ and $a\neq b$. 

In the numerical analysis, we retain the fermion masses and take $\Gamma_t=1.41$~GeV, obtaining $\Gamma_{h_{95}}\in[0.194,0.224]$~MeV and $\Gamma_{h_{125}}\in[3.493,3.504]$~MeV. As shown in Table~\ref{tab:FCNCHiggs}, all flavor-changing top-quark and light Higgs decays are strongly suppressed. The largest branching ratios are of order $10^{-8}$ for $t\to ch_{95}$ and $h_{95}\to\mu^\pm\tau^\mp$, making their experimental observation challenging.
\begin{table}[t]
\bc
\begin{tabular}{lcc}
\hline\hline
Decay & $h_i=h_{95}$ & $h_i=h_{125}$\\
\hline
$t\to uh_i$ & $4.58\times10^{-9}$ & $1.85\times10^{-11}$\\
$t\to ch_i$ & $3.46\times10^{-8}$ & $1.40\times10^{-10}$\\
$h_i\to e^\pm\mu^\mp$ & $1.61\times10^{-15}$ & $1.60\times10^{-17}$\\
$h_i\to e^\pm\tau^\mp$ & $2.41\times10^{-12}$ & $8.41\times10^{-16}$\\
$h_i\to\mu^\pm\tau^\mp$ & $2.25\times10^{-8}$ & $1.33\times10^{-11}$\\
\hline\hline
\end{tabular}
\ec
\caption{Maximum branching ratios of flavor-changing top-quark and light Higgs decays among the 692 accepted Yukawa configurations.}
\label{tab:FCNCHiggs}
\end{table}

\section{Gauge sector and collider phenomenology}\label{sec:collider}
\subsection{Neutral gauge boson}
Kinetic mixing between the two Abelian gauge fields is allowed and can be generated radiatively by the scalar sector. Assuming vanishing kinetic mixing at the UV scale $M$, a leading-logarithmic estimate without threshold corrections gives a mixing parameter of order $5\times10^{-4}$ at $Q=m_{Z'}$ for the representative benchmark. We neglect kinetic mixing in the following analysis.
\be
M_{\rm gauge}^2=
\begin{pmatrix}
\fr{g_Z^2v^2}{4} & g_Zg_Rr(v_2^2-3v_1^2)\\
g_Zg_Rr(v_2^2-3v_1^2) & 4g_R^2r^2(\La^2+v_2^2+9v_1^2)
\end{pmatrix},
\ee
where $Z_0$ is the SM-like field, $B_R$ the $U(1)_R$ field, and $g_Z=\sqrt{g^2+g_Y^2}$. For $\La\gg v$, $m_{Z'}\simeq2g_R|r|\La$ and neutral gauge mixing is suppressed.

The first-generation right-handed contact coefficient, neglecting fermion and gauge mixing, is $|C_{eq}^{RR}|\simeq36g_R^2r^2/m_{Z'}^2\simeq9/\La^2$. Reducing $g_R$ does not suppress it; ATLAS nonresonant dilepton searches motivate $\La\gtrsim30$ TeV~\cite{ATLAS:2020yat}. We impose $\max_{f=u,d,e}|g_{Z'e_R}g_{Z'f_R}|/m_{Z'}^2<10^{-2}$ TeV$^{-2}$ in the fermion mass basis and the indicative gauge-loop condition $\mathcal R_g=3(2g_Rr)^4/(16\pi^2\la_4)<1$.

Using CTEQ6L1 PDFs~\cite{Pumplin:2002vw}, we calculate the LO Drell--Yan production cross section at $\sqrt{s}=13$ TeV, including all kinematically accessible two-body decay channels in the total $Z'$ width. We compare the predicted dilepton signals with the observed 95\% CL ATLAS and CMS limits, accounting for the resonance mass and total width~\cite{ATLAS:2019erb,CMS:2021ctt}. For CMS we use the 0.6\% and 3\% reference widths (the 0.6\% limit for narrower states); since the two light-lepton rates are nearly equal, we conservatively compare the larger rate with the combined limit quoted per flavor, rather than their sum. For the ATLAS fiducial comparison at 13 TeV, we include the geometric acceptance for $p_T^\ell>30$ GeV and $|\eta_\ell|<2.5$, together with the finite-width integration and lower dilepton-mass cut $m_{\ell\ell}>m_{Z'}-2\Gamma_{Z'}$.

To estimate higher-order and PDF effects, we introduce the effective factor $K_{\rm eff}(m_{Z'})=\sigma_{\rm ref}^{\rm collab}(m_{Z'})/\sigma_{\rm ref}^{\rm LO}(m_{Z'})$, defined as the ratio of the experimental collaborations' reference predictions to our corresponding LO results. At 13 TeV, using the $Z'_{\rm SSM}$ benchmark, we obtain $K_{\rm eff}\simeq1.21$--$1.34$ for ATLAS and $1.01$--$1.36$ for CMS within the calibration intervals of 2.00--5.50 and 1.18--5.44 TeV, respectively. At 14 TeV, using the $Z'_\psi$ benchmark for ATLAS and $Z'_{\rm SSM}$ for CMS, the corresponding factors are $0.89$--$1.13$ and $1.35$--$1.56$ within the intervals of 3.05--5.42 and 3.02--6.98 TeV, respectively. These factors are applied only within their calibration intervals. In particular, the ATLAS HL-LHC projection should be interpreted as indicative owing to its limited calibration range.

\begin{figure}[t]
\bc
\includegraphics[width=\textwidth]{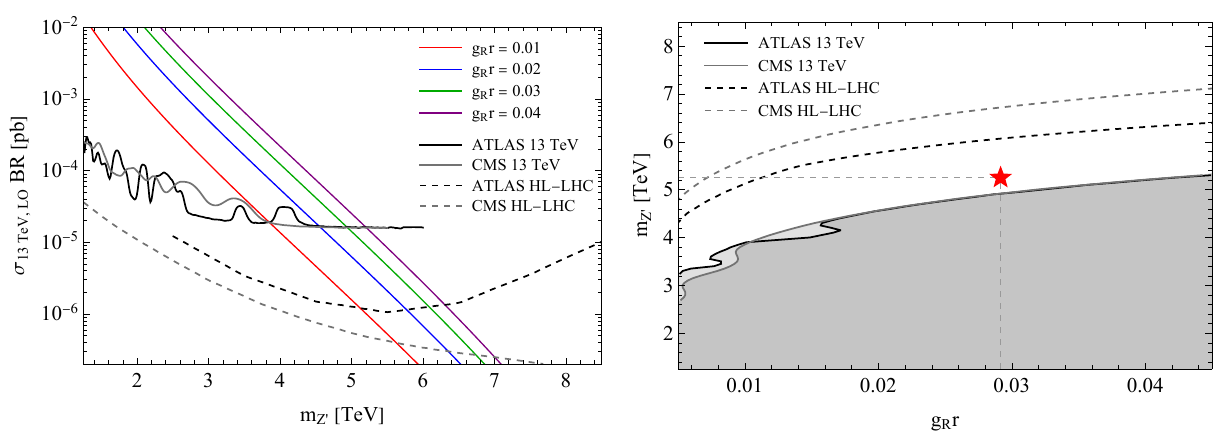}
\ec
\caption{Left panel: LO dilepton production cross sections for representative values of $g_Rr$, compared with the observed ATLAS and CMS limits at 13 TeV~\cite{ATLAS:2019erb,CMS:2021ctt} and the projected HL-LHC sensitivities at 14 TeV with $3~\mathrm{ab}^{-1}$~\cite{ATLAS:2018tvr,CMS:2022gho}. The experimental curves are expressed in terms of equivalent LO inclusive cross sections at 13~TeV. Right panel: corresponding constraints in the $(g_Rr,m_{Z'})$ plane. The shaded regions denote the current exclusions within the adopted comparison procedure, while the dashed curves indicate the projected sensitivities. The red star marks the selected benchmark.}
\label{fig:Zpcollider}
\end{figure}

Figure~\ref{fig:Zpcollider} shows the LO dilepton production cross sections for four representative values of $g_Rr$ and the corresponding constraints in the $(g_Rr,m_{Z'})$ plane. For illustration, the experimental limits and projected sensitivities are expressed in terms of equivalent inclusive cross sections at 13~TeV, accounting for the fiducial acceptance and the change in parton luminosities between 13 and 14~TeV, where appropriate. The exclusion boundaries are determined using width-dependent limits at LO, whereas the numerical classification of the sampled configurations below includes the effective $K$-factors within their calibration ranges.

All 692 accepted Yukawa configurations share the same gauge sector, characterized by $\La=90$~TeV and $g_Rr=0.02917$, yielding
\be
m_{Z'}\simeq5.25~\mathrm{TeV},\hs
\Gamma_{Z'}\simeq32.10~\mathrm{GeV},\hs
\Gamma_{Z'}/m_{Z'}\simeq0.00611.
\ee
The contact-interaction coefficient and gauge-loop ratio are $1.11\times10^{-3}$~TeV$^{-2}$ and $\mathcal R_g\simeq0.341$, respectively. The predicted dilepton rates relative to the observed ATLAS and CMS limits are 0.587 and 0.658, respectively; the benchmark satisfies both comparisons.

We further examine the electroweak precision constraints using the oblique parameters $S$, $T$, and $U$, including the scalar contributions and the tree-level effect of neutral gauge-boson mixing. For the selected benchmark, we obtain
\be
(S,T,U)\simeq(-0.00189,0.00415,0.0000495).
\ee
Using the adopted electroweak fit $(S,T,U)_{\rm exp}=(0.04,0.09,-0.02)$ with uncertainties $(0.11,0.14,0.11)$ and correlation coefficients $(\rho_{ST},\rho_{SU},\rho_{TU})=(0.92,-0.68,-0.87)$, we obtain $\chi^2_{\rm EW}=2.24$, below the 95\% confidence-level threshold of 7.81. Hence, the benchmark is consistent with the adopted electroweak precision constraints within the oblique approximation.

\subsection{Heavy scalar signals}
The additional active scalars have masses of approximately 700--800 GeV, as listed in Sec.~\ref{95GeV}. Using CTEQ6L1 PDFs at $\sqrt{s}=13$~TeV, we obtain LO single-resonance production cross sections of approximately 1.96 fb for both $h_3$ and $\mathcal A_1$, 11.29--13.94 fb for $h_4$, and 21.93--26.37 fb for $\mathcal A_2$. The inclusive charged-scalar cross sections, summed over both charges, are approximately 4.66 and 0.54--0.56 fb for $H_1^\pm$ and $H_2^\pm$, respectively.

The total widths include kinematically accessible fermionic, scalar-pair, and gauge-boson channels. The combined dimuon signal from $h_3$ and $\mathcal A_1$ is below $8.5\times10^{-6}$ fb, and the summed inclusive dijet rate is 3.99--4.72 fb. The dominant fermionic signal is $\mathcal A_2\to t\bar t$, with a best-fit branching fraction of about 89\% and a cross section of 19.56--23.52 fb across the sample. The corresponding $h_4\to t\bar t$ and single-resonance $H_2^\pm\to tb$ rates are 3.44--4.62 and 0.51--0.53 fb, respectively.

We also calculate electroweak scalar-pair production through $\gamma$, $Z$, $Z'$ and $W^\pm$ exchanges, retaining interference among neutral gauge-boson amplitudes. Channels involving additional active scalars have cross sections below 0.12 fb each. The top-associated $H_2^\pm$ cross section in the five-flavor scheme reaches 6.06--6.99 fb, giving $tb$ and $\tau\nu$ signals of 5.66--6.62 and 0.050--0.087 fb. Inert-scalar production is larger: approximately 14.2, 14.4, 25.4 and 25.4 fb for $\eta^+\eta^-$, $\mathcal R_1\mathcal I_1$, $\eta^\pm\mathcal R_1$ and $\eta^\pm\mathcal I_1$, respectively. Their compressed spectrum motivates dedicated searches for soft visible decay products.

To constrain the predominantly $\phi_1$-like scalars, we compare the predicted electron-channel signals with the observed ATLAS limits at 13 TeV with $139~\mathrm{fb}^{-1}$~\cite{ATLAS:2019erb,ATLAS:2019lsy}. Since $h_3$ and $\mathcal A_1$ are nearly degenerate, their dielectron rates are added, neglecting interference. Over the 692 selected configurations, the inclusive rates are
\be
\sigma_{ee}^{h_3+\mathcal A_1}=(1.531-1.554)\times10^{-2}~\mathrm{fb},\hs
\sigma_{e\nu}^{H^\pm}=(8.816-8.860)\times10^{-3}~\mathrm{fb}.
\ee
We compare the inclusive dielectron rates with the corresponding ATLAS narrow-resonance fiducial limits. For the electron-neutrino channel, we conservatively use the smallest model-independent visible cross-section limit of $0.022$ fb reported by ATLAS, irrespective of the transverse-mass threshold. The resulting signal-to-limit ratios do not exceed $0.052$ and $0.403$, respectively, and remain below unity even with an illustrative $K$ factor of two. These comparisons indicate that the calculated single-resonance signals are compatible with the adopted limits.

We further compare the $\tau^+\tau^-$ and top-associated $tb$ and $\tau\nu$ signals with ATLAS reference limits~\cite{ATLAS:2020zms,ATLAS:2021upq,ATLAS:2018gfm}. The largest calculated ditau rate is 0.336 fb for $\mathcal A_2\to\tau^+\tau^-$. All these calculated rates lie below the adopted reference limits, including with an illustrative common $K$ factor of two.

The $t\bar t$ searches~\cite{ATLAS:2024vxm} are also relevant. Although $|\kappa_t^{h_4}|\lesssim0.255$ and $|\kappa_t^{\mathcal A_2}|\lesssim0.270$, the relative widths are below the smallest width hypothesis in that analysis. We therefore do not infer an experimental exclusion from the $t\bar t$ rates. All scalar comparisons here use LO production; a dedicated recast including interference, additional production mechanisms, cascades, and the compressed inert spectrum is needed for a comprehensive collider assessment.

\section{Conclusion}\label{conclu}

We have investigated the 95 GeV excesses within a family-dependent $U(1)_R$ extension of the SM with three active Higgs doublets. The radiatively induced VEV $v_1$ and higher-dimensional Yukawa interactions alleviate, but do not eliminate, the charged-fermion Yukawa hierarchy. The combined type-I seesaw and scotogenic mechanisms reproduce the observed neutrino oscillation parameters with one massless neutrino at the considered order. The residual gauge parity stabilizes the lightest odd scalar, which constitutes a potential dark matter component.

A local Yukawa scan around a common scalar and gauge benchmark yields 692 configurations satisfying the adopted numerical constraints. The best-fit signal strengths are $(\mu_{\gamma\gamma}^{95},\mu_{b\bar b}^{95},\mu_{\tau\tau}^{95})\simeq(0.206,0.087,0.489)$, with $\chi_{\rm tot}^2\simeq31.12$. The diphoton and $b\bar b$ excesses are accommodated within their individual $1\sigma$ intervals and the ditau excess within $2\sigma$, while satisfying the top-associated production bound. The charged-scalar loops reduce the diphoton partial widths of $h_{95}$ and $h_{125}$ by approximately $8.2\%$ and $6.2\%$, respectively. Thus, the interpretation relies on nonuniversal Higgs couplings rather than an enhancement from additional charged scalars.

For the selected benchmark, $v_1=1$ GeV and $\La=90$ TeV, the additional active scalars have masses around 700--800 GeV, and the new gauge boson has a mass of approximately 5.25 TeV. The benchmark satisfies the adopted flavor and electroweak precision constraints and the calibrated $Z'$ dilepton comparisons. The calculated heavy-scalar signals also lie below the adopted electron, tau, and $tb$ reference limits. A comprehensive collider assessment, including $t\bar t$ interference, cascade decays, and the compressed inert spectrum, remains necessary.

Although the selected configurations pass tree-level perturbative unitarity and the adopted one-loop vacuum tests, sizable quadratic counterterms leave the question of naturalness open. A UV completion explaining the suppression of additional symmetry-allowed operators, full RG evolution with threshold matching, and a dedicated dark matter analysis are left for future work.

\section*{Acknowledgments}

This research is funded by the Vietnam National Foundation for Science and Technology Development (NAFOSTED) under grant number NAFOSTED-TT-NCB-DL-2026-066.

\appendix
\section{\label{poten}Renormalizable scalar potential}
For the scalar content shown in Table \ref{tab2}, the scalar potential of our model can be decomposed as $V_{\rm ren}=V_{\rm even}+V_{\rm odd}+V_{\rm mix}$, where
\bea
V_{\rm even} &=& \mu_1^2\phi_1^\dagger\phi_1 + \mu_2^2\phi_2^\dagger\phi_2 +\mu_3^2\phi_3^\dagger\phi_3 + \mu_4^2\chi^*\chi + \la_1(\phi_1^\dagger\phi_1)^2 + \la_2(\phi_2^\dagger\phi_2)^2 + \la_3(\phi_3^\dagger\phi_3)^2\crn
&& + \la_4(\chi^*\chi)^2 + (\phi_3^\dagger\phi_3)(\la_5\phi_1^\dagger\phi_1+ \la_6\phi_2^\dagger \phi_2+ \la_7\chi^*\chi)+ \la_8(\phi_3^\dagger\phi_1)(\phi_1^\dagger\phi_3)\crn
&&+ \la_9 (\phi_3^\dagger\phi_2)(\phi_2^\dagger\phi_3)+ (\phi_2^\dagger\phi_2)(\la_{10}\phi_1^\dagger\phi_1+ \la_{11}\chi^*\chi)+ \la_{12}(\phi_2^\dagger\phi_1)(\phi_1^\dagger\phi_2)\crn
&&+ \la_{13}(\phi_1^\dagger\phi_1)(\chi^*\chi)+[\tilde{\mu}_1(\phi_3^\dagger\phi_2)\chi+ \text{H.c.}],\\
V_{\rm odd} &=& \mu_5^2\eta^\dagger\eta + \mu_6^2\rho_1^*\rho_1 + \mu_7^2\rho_2^*\rho_2 + \la_{14}(\eta^\dagger\eta)^2 + \la_{15}(\rho_1^*\rho_1)^2+ \la_{16}(\rho_2^*\rho_2)^2 \crn
&& + (\eta^\dagger\eta)(\la_{17}\rho_1^*\rho_1+ \la_{18}\rho_2^*\rho_2)+ \la_{19}(\rho_1^*\rho_1)(\rho_2^*\rho_2)+[\la_{20}\rho_1^3\rho_2^*+\text{H.c.}],\eea
and \bea
V_{\rm mix} &=&(\phi_3^\dagger \phi_3)(\la_{21}\eta^\dagger \eta+\la_{22} \rho_1^*\rho_1+\la_{23} \rho_2^*\rho_2)+\la_{24} (\phi_3^\dagger\eta)(\eta^\dagger\phi_3)\crn
&&+ (\phi_2^\dagger \phi_2)(\la_{25}\eta^\dagger\eta+\la_{26}\rho_1^*\rho_1+\la_{27}\rho_2^*\rho_2)+\la_{28}(\phi_2^\dagger\eta)(\eta^\dagger\phi_2)\crn
&&+(\phi_1^\dagger \phi_1)(\la_{29}\eta^\dagger\eta+\la_{30}\rho_1^*\rho_1+\la_{31}\rho_2^*\rho_2)+\la_{32} (\phi_1^\dagger\eta)(\eta^\dagger\phi_1)\crn
&&+(\chi^*\chi)(\la_{33}\eta^\dagger\eta+\la_{34}\rho_1^*\rho_1+\la_{35}\rho_2^*\rho_2)+[\tilde{\mu}_2(\phi_3^\dagger\eta)\rho_1^*+\tilde{\mu}_3(\phi_2^\dagger\eta)\rho_2^*+\tilde{\mu}_4\chi^*\rho_1^2\crn
&&+\tilde{\mu}_5\rho_1^*\rho_2\chi^*+ \la_{36}(\phi_3^\dagger \eta)\chi^*\rho_1+ \la_{37}(\phi_3^\dagger \eta)\chi\rho_2^* +\la_{38}(\phi_2^\dagger\eta)\chi^*\rho_1^*+\la_{39}(\eta^\dagger\phi_1)\chi^*\rho_2^*\crn
&&+(\phi_3^\dagger\phi_2)(\la_{40}\rho_1^2+\la_{41}\rho_1^*\rho_2)+\la_{42}(\phi_1^\dagger\phi_3)\rho_2^2+\la_{43}\chi^2\rho_1^*\rho_2^*+ \text{H.c.}].
\eea
The $\la_i$ are dimensionless, while $\mu_i^2$ and $\tilde\mu_i$ have mass dimensions two and one, respectively. The non-Hermitian operators may have complex coefficients, but we take all scalar-potential parameters real so that the tree-level potential is CP conserving. The matched effective potential also includes the dimension-five term in Eq.~(\ref{eq:Veff}).

\section{\label{condition1}Boundedness-from-below conditions for the scalar potential}
We require $\la_i>0$ for $i=1,2,3,4,14,15,16$. With $X=(|\phi_1|^2,|\phi_2|^2,|\phi_3|^2,|\chi|^2,|\eta|^2,|\rho_1|^2,|\rho_2|^2)$, the Cauchy--Schwarz and arithmetic--geometric mean inequalities imply
\be
V_4\geq\sum_{i=1}^{7}a_iX_i^2+\sum_{i<j}b_{ij}X_iX_j,
\label{eq:bfb-lower}
\ee
where
\bea
a_1&=&\la_1,\hs a_2=\la_2,\hs a_3=\la_3,\hs a_4=\la_4,\\
a_5&=&\la_{14},\hs a_6=\la_{15}-\frac32|\la_{20}|-|\la_{40}|,\hs a_7=\la_{16}-\frac12|\la_{20}|-|\la_{42}|.
\eea
To obtain a less restrictive lower bound on the quartic potential, we introduce two positive auxiliary parameters $\omega$ and $z$. For instance, $2|\lambda_{36}|\sqrt{X_3X_5X_4X_6}
\leq |\lambda_{36}|(\omega X_3X_5+\frac{X_4X_6}{\omega})$, with analogous bounds for the terms proportional to $\lambda_{37}$, $\lambda_{38}$, and $\lambda_{39}$. The mixed coefficients are
\bea
b_{12}&=&\la_{10}+\min(0,\la_{12}),\hs b_{13}=\la_5+\min(0,\la_8)-|\la_{42}|,\hs b_{14}=\la_{13},\\
b_{15}&=&\lambda_{29}+\min(0,\la_{32})-z|\la_{39}|,\hs b_{16}=\la_{30},\hs b_{17}=\la_{31},\\
b_{23}&=&\la_6+\min(0,\la_9)-|\la_{40}|-|\la_{41}|,\hs b_{24}=\la_{11},\hs b_{25}=\la_{25}+\min(0,\la_{28})-\omega|\la_{38}|,\\
b_{26}&=&\la_{26},\hs b_{27}=\la_{27},\hs b_{34}=\la_7,\hs b_{35}=\la_{21}+\min(0,\la_{24})
-\omega(|\la_{36}|+|\la_{37}|),\\
b_{36}&=&\la_{22},\hs b_{37}=\la_{23},\hs b_{45}=\la_{33},\hs b_{46}=\la_{34}
-\frac{|\la_{36}|+|\la_{38}|}{\omega}-|\la_{43}|,\\
b_{47}&=&\la_{35}-\frac{|\la_{37}|}{\omega}-\frac{|\la_{39}|}{z}-|\la_{43}|,\hs b_{56}=\la_{17},\hs b_{57}=\la_{18},\hs b_{67}=\la_{19}-|\la_{41}|.
\eea
The lower bound in Eq.~(\ref{eq:bfb-lower}) is $V_4\geq X^TBX$, where $B_{ii}=a_i$ and $B_{ij}=b_{ij}/2$ for $i\neq j$. Strict copositivity of $B$ is sufficient for BFB. We first impose $a_i>0$ and $b_{ij}+2\sqrt{a_i a_j}>0$. Setting $Y_i=\sqrt{a_i}X_i$ and $D_{ij}=B_{ij}/\sqrt{a_i a_j}$, we define the unit simplex $\Delta_7=\{Y:Y_i\geq0,\sum_iY_i=1\}$. The strict copositivity condition becomes
\be
q_{\min}\equiv\min_{Y\in\Delta_7}Y^TDY>0.
\label{eq:bfb-sufficient}
\ee
In the numerical analysis we examine all $2^7-1=127$ nonempty subsets $I\subseteq\{1,\ldots,7\}$. For each principal submatrix $D_I$, we solve $2D_IY_I+\xi\mathbf1_I=0$ with $\mathbf1_I^TY_I=1$ and retain nonnegative stationary solutions. A singular stationary system invalidates the certificate for that auxiliary weight choice. The smallest value among retained solutions defines $q_{\min}$, which must exceed $10^{-10}$. We vary the positive auxiliary weights $\omega$ and $z$ and accept a parameter configuration only if a choice of these weights certifies strict copositivity. These weights are auxiliary parameters rather than physical ones. For the representative benchmark, the choice $(\omega,z)=(1,24)$ yields $q_{\min}\simeq9.16\times10^{-3}$, explicitly certifying strict copositivity of the quartic lower bound. The criterion is sufficient, not necessary, and applies only to the renormalizable quartic potential; the dimension-five operator is valid only within the EFT domain.

\section{\label{condition2}Conditions for the desired vacuum configuration}

On real neutral backgrounds $\mathbf b=(b_1,b_2,b_3,b_\chi)$, the matched potential is $V_0(\mathbf b)=V_{\rm ren}(\mathbf b)+\mu_{31}^2b_1b_3(b_\chi/\La)^3$, with $\mu_{31}^2=C_5\La^3/(2\sqrt2)$ held fixed in differentiation. At the target $\mathbf v=(v_1,v_2,v_3,\La)$, stationarity gives
\bea
0&=&v_1(m_{1,\rm eff}^2+\lambda_1v_1^2)
+\mu_{31}^2v_3,\\
\mu_2^2&=&-\lambda_2v_2^2
-\frac{1}{2}\left[(\lambda_{10}+\lambda_{12})v_1^2
+(\lambda_6+\lambda_9)v_3^2+\lambda_{11}\Lambda^2\right]
-\frac{\tilde{\mu}_1v_3\Lambda}{\sqrt{2}v_2},\\
\mu_3^2&=&-\lambda_3v_3^2
-\frac{1}{2}\left[(\lambda_5+\lambda_8)v_1^2
+(\lambda_6+\lambda_9)v_2^2+\lambda_7\Lambda^2\right]
-\frac{\tilde{\mu}_1v_2\Lambda}{\sqrt{2}v_3}
-\mu_{31}^2\frac{v_1}{v_3},\\
\mu_4^2&=&-\lambda_4\Lambda^2
-\frac{1}{2}\left(\lambda_{13}v_1^2
+\lambda_{11}v_2^2+\lambda_7v_3^2\right)
-\frac{\tilde{\mu}_1v_2v_3}{\sqrt{2}\Lambda}
-3\mu_{31}^2\frac{v_1v_3}{\Lambda^2}.
\label{eq:vacuum-stationarity}
\eea

Besides requiring positive physical squared masses, we compare the target with the origin and the minima on the seven single-field axes, $V_i^{\rm min}=-(\mu_i^2)^2/(4\la_{k_i})$ for $\mu_i^2<0$ and zero otherwise, where $k_i=(1,2,3,4,14,15,16)$. We sample $t\mathbf v$ and $(v_1,v_2,v_3,t\La)$ for $t\in[0,2]$, and $(1-t)\mathbf v+t\mathbf b_i$ to the four active neutral-axis extrema $\mathbf b_i$ for $t\in[0,1]$, in steps of 0.025. We reject points with a lower tested energy beyond the tolerance $10^{-10}\max(1~{\rm GeV}^4,|V_0(\mathbf v)|)$. For the selected scalar benchmark, we additionally perform a bounded multistart minimization of the full matched tree potential involving 22 real field components. The absolute values of the real field coordinates are bounded by $1.25\La$ for the two components of $\chi$ and by $2m_{Z'}$ for all other components. No deeper configuration is found within this search domain, using an absolute energy-gap tolerance of 10 GeV$^4$.

At one loop, we use $V_{\rm 1L}=V_{\rm ren}+{\rm Re}\,V_{\rm CW}+\delta V$, avoiding double counting of the dimension-five term. The Coleman--Weinberg contribution is evaluated in the Landau-gauge approximation,
\be
{\rm Re}\,V_{\rm CW}=
\frac{1}{64\pi^2}\sum_\alpha n_\alpha m_\alpha^4
\left[\ln\frac{|m_\alpha^2|}{Q^2}-c_\alpha\right],
\ee
where $n_\alpha$ denotes the signed number of degrees of freedom, with $c_\alpha=3/2$ for scalars and fermions and $c_\alpha=5/6$ for gauge bosons. The imaginary contributions associated with negative field-dependent squared masses are treated as diagnostics rather than included in the energy comparison. Finite matching preserves target tadpoles and selected CP-even curvature-matrix elements and includes quadratic counterterms in the inert sector. We reconstruct logarithmic scalar and gauge contributions along 37 independent operator directions, maintaining the finite matching at $Q=m_{Z'}$. The charged-fermion CW terms and active matching counterterms are reevaluated as the Yukawa couplings vary.

We require the absolute relative counterterms of $\la_2$, $\la_3$, $\la_4$, $\la_6+\la_9$, $\la_7$, and $\la_{11}$ to be below unity at $Q=m_{Z'}/2$, $m_{Z'}$, and $2m_{Z'}$. The one-loop vacuum tests cover real neutral active and general inert backgrounds, combining a sampled-field analysis with bounded multistart minimization of the common lower envelope of the potential gaps (Table~\ref{tab:vacuumCW}).

\begin{table}[h!]
\bc
\begin{tabular}{lrc}
\hline\hline
$Q$ & Accepted configurations & Acceptance fraction\\
\hline
$m_{Z'}/2$ & 1611 & $100\%$\\
$m_{Z'}$ & 1611 & $100\%$\\
$2m_{Z'}$ & 692 & $42.95\%$\\
\hline
All three scales & 692 & $42.95\%$\\
\hline\hline
\end{tabular}
\ec
\caption{Results of the mixed-field one-loop vacuum screening supplemented by the common-envelope multistart minimization for 1611 configurations.}
\label{tab:vacuumCW}
\end{table}

For all 692 surviving configurations, the CP-even curvature matrix remains positive definite at the three scales, with smallest eigenvalue approximately $9.07\times10^3$ GeV$^2$. The maximum absolute relative counterterm over the six monitored combinations ranges from 0.891 to 0.913. The common scalar benchmark also satisfies tree-level perturbative unitarity of the renormalizable contact interactions, with $\max|a_0|\simeq0.288<1/2$. Nevertheless, the renewed inert scalar--gauge matching yields $|\delta\mu_5^2/\mu_5^2|\simeq6.50$ at $Q=m_{Z'}$. Thus, the small residual corrections to the matched scalar masses do not establish quadratic naturalness. These diagnostics support local stability and viability within the tested domain, not global stability: a complete treatment of charged and complex active backgrounds at one loop, odd-background-dependent fermion mixing, and full RG evolution with threshold matching is still required.

\section{\label{app:scalarmass}Mass matrices of $P_R$-odd scalars}
The charged inert mass is given in Sec.~\ref{model}. In the CP-even basis $(R,R_1,R_2)$, the matrix is
\be
M_R^2=\fr12\begin{pmatrix}
m_\eta^2 & (\la_{36}\La+\sqrt2\tilde{\mu}_2)v_3+\la_{38}v_2\La & (\la_{37}v_3+\la_{39}v_1)\La+\sqrt2\tilde{\mu}_3v_2\\
& m_{\rho_1}^2+2\la_{40}v_2v_3+2\sqrt2\tilde{\mu}_4\La & \la_{41}v_2v_3+(\sqrt2\tilde{\mu}_5+\la_{43}\La)\La\\
& & m_{\rho_2}^2+2\la_{42}v_1v_3
\end{pmatrix},
\ee
with the lower triangular entries fixed by symmetry, and
\bea
m_\eta^2&=&2\mu_5^2+(\la_{21}+\la_{24})v_3^2+(\la_{25}+\la_{28})v_2^2+(\la_{29}+\la_{32})v_1^2+\la_{33}\La^2,\\
m_{\rho_1}^2&=&2\mu_6^2+\la_{22}v_3^2+\la_{26}v_2^2+\la_{30}v_1^2+\la_{34}\La^2,\\
m_{\rho_2}^2&=&2\mu_7^2+\la_{23}v_3^2+\la_{27}v_2^2+\la_{31}v_1^2+\la_{35}\La^2.
\eea

Similarly, in the CP-odd basis $(I,I_1,I_2)$, the corresponding mass-squared matrix is
\be
M_I^2=\fr12\begin{pmatrix}
m_\eta^2 & (-\la_{36}\La+\sqrt2\tilde{\mu}_2)v_3+\la_{38}v_2\La & (\la_{37}v_3-\la_{39}v_1)\La+\sqrt2\tilde{\mu}_3v_2\\
& m_{\rho_1}^2-2\la_{40}v_2v_3-2\sqrt2\tilde{\mu}_4\La & \la_{41}v_2v_3+(\sqrt2\tilde{\mu}_5-\la_{43}\La)\La\\
& & m_{\rho_2}^2-2\la_{42}v_1v_3
\end{pmatrix}.
\ee
The opposite signs of the $\tilde\mu_4$ and $\la_{36,39,40,42,43}$ contributions induce different CP-even and CP-odd scalar spectra and mixing matrices. For the representative benchmark, the mass insertion associated with $\tilde\mu_4$ satisfies $2\sqrt2|\tilde\mu_4|\La/m_{\rho_1}^2\simeq0.481$, and is therefore not sufficiently small to justify a mass-insertion expansion. Throughout the numerical analysis, we diagonalize the complete mass matrices without expanding in these insertions. On real neutral active backgrounds with vanishing inert fields, the field-dependent masses are obtained by replacing $v_i\to b_i$ and $\La\to b_\chi$, keeping all potential parameters fixed.

\bibliographystyle{JHEP}

\bibliography{combine}

\end{document}